\documentclass[aip,jcp,reprint,amsmath,amssymb,floatfix]{revtex4-2}
\usepackage[T1]{fontenc}
\usepackage[utf8]{inputenc}
\usepackage{mathtools,amsthm,bm,booktabs,graphicx,microtype,xurl}
\usepackage[hidelinks]{hyperref}
\newtheorem{theorem}{Theorem}
\newtheorem{proposition}{Proposition}
\newtheorem{lemma}{Lemma}
\newtheorem{corollary}{Corollary}

\theoremstyle{remark}

\newcommand{\HF}{\mathrm{HF}}
\newcommand{\Nop}{\hat N}
\newcommand{\ev}[1]{\langle #1\rangle}
\newcommand{\Adag}[2]{A_{#1}^{#2\dagger}}
\newcommand{\Aop}[2]{A_{#1}^{#2}}
\makeatletter
\providecommand{\suppref}[1]{\@ifundefined{suppref@#1}{\textbf{??}}{\@nameuse{suppref@#1}}}
\expandafter\def\csname suppref@s:sec:setting\endcsname{S1}
\expandafter\def\csname suppref@s:eq:wpq\endcsname{S1}
\expandafter\def\csname suppref@s:sec:tangent\endcsname{S2}
\expandafter\def\csname suppref@s:sec:identity\endcsname{S2.1}
\expandafter\def\csname suppref@s:sec:reduction\endcsname{S2.2}
\expandafter\def\csname suppref@s:eq:coherence\endcsname{S4}
\expandafter\def\csname suppref@s:eq:energybound\endcsname{S5}
\expandafter\def\csname suppref@s:sec:hfpoint\endcsname{S2.3}
\expandafter\def\csname suppref@s:sec:schur\endcsname{S2.4}
\expandafter\def\csname suppref@s:sec:equiv\endcsname{S2.5}
\expandafter\def\csname suppref@s:sec:t2p\endcsname{S3}
\expandafter\def\csname suppref@s:sec:thmt2p\endcsname{S3.1}
\expandafter\def\csname suppref@s:sec:ph\endcsname{S3.2}
\expandafter\def\csname suppref@s:sec:mp3\endcsname{S3.3}
\expandafter\def\csname suppref@s:eq:finitestage\endcsname{S14}
\expandafter\def\csname suppref@s:sec:extensive\endcsname{S3.4}
\expandafter\def\csname suppref@s:sec:uniform\endcsname{S3.5}
\expandafter\def\csname suppref@s:sec:t2\endcsname{S4}
\expandafter\def\csname suppref@s:sec:t2obstruction\endcsname{S4.1}
\expandafter\def\csname suppref@s:sec:dressed\endcsname{S4.2}
\expandafter\def\csname suppref@s:sec:spectator\endcsname{S4.3}
\expandafter\def\csname suppref@s:sec:t2fail\endcsname{S4.4}
\expandafter\def\csname suppref@tab:t2fail\endcsname{SI}
\expandafter\def\csname suppref@tab:t2scan\endcsname{SII}
\expandafter\def\csname suppref@s:sec:hastings\endcsname{S5}
\expandafter\def\csname suppref@s:sec:hastingspqg\endcsname{S5.1}
\expandafter\def\csname suppref@eq:hastings\endcsname{S24}
\expandafter\def\csname suppref@prop:hastings\endcsname{S1}
\expandafter\def\csname suppref@eq:pseudo\endcsname{S25}
\expandafter\def\csname suppref@s:sec:thm3\endcsname{S5.2}
\expandafter\def\csname suppref@thm:hastings-t2\endcsname{S2}
\expandafter\def\csname suppref@eq:thm3\endcsname{S27}
\expandafter\def\csname suppref@s:sec:spectatormodel\endcsname{S5.3}
\expandafter\def\csname suppref@s:sec:secondorder\endcsname{S6}
\expandafter\def\csname suppref@tab:ratios\endcsname{SIII}
\expandafter\def\csname suppref@sec:replication\endcsname{S6.3}
\expandafter\def\csname suppref@fig:e4\endcsname{1}
\expandafter\def\csname suppref@tab:replication\endcsname{SIV}
\expandafter\def\csname suppref@s:sec:numerics\endcsname{S7}
\expandafter\def\csname suppref@s:sec:solver\endcsname{S7.1}
\expandafter\def\csname suppref@s:sec:extrapolation\endcsname{S7.2}
\expandafter\def\csname suppref@s:sec:errors\endcsname{S7.3}
\expandafter\def\csname suppref@s:tab:e4\endcsname{SV}
\expandafter\def\csname suppref@s:sec:replication\endcsname{S7.4}
\expandafter\def\csname suppref@s:sec:discussion\endcsname{S8}
\expandafter\def\csname suppref@s:sec:densitydensity\endcsname{S8.1}
\expandafter\def\csname suppref@app:lemma\endcsname{S9}
\expandafter\def\csname suppref@tab:analogy\endcsname{SVI}
\expandafter\def\csname suppref@app:lambda\endcsname{S10}
\expandafter\def\csname suppref@app:symbols\endcsname{S11}
\expandafter\def\csname suppref@tab:lambda\endcsname{SVII}
\expandafter\def\csname suppref@tab:symbols\endcsname{SVIII}
\makeatother

\newcommand{\numCexEShared}{3000}
\newcommand{\numCexEtwo}{-6006}
\newcommand{\numCexNuShared}{31/20}
\newcommand{\numCexObjective}{-6152.35}
\newcommand{\numCexScanFailMin}{15}
\newcommand{\numCexScanOkMax}{12}

\newcommand{\numCexScanRatioMax}{1.32}
\newcommand{\numCexScanRatioMaxE}{100}
\newcommand{\numCexScanTol}{1.0\times10^{-3}}

\newcommand{\numCexWShared}{2}

\newcommand{\numClarabelVersion}{0.11.1}
\newcommand{\numClusterList}{$1\sigma_g\alpha1\sigma_g\beta\to2\sigma_u\alpha2\sigma_u\beta$, $1\sigma_g\alpha1\sigma_u\beta\to2\sigma_g\alpha2\sigma_u\beta$, $1\sigma_g\alpha1\sigma_u\beta\to2\sigma_g\beta2\sigma_u\alpha$, $1\sigma_u\alpha1\sigma_u\beta\to2\sigma_u\alpha2\sigma_u\beta$}

\newcommand{\numClusterUnpartnered}{$1\sigma_g\alpha$, $1\sigma_u\beta$, $2\sigma_u\alpha$, $2\sigma_u\beta$}
\newcommand{\numClusterUnpartneredCount}{4}
\newcommand{\numDeficitThreshold}{1.005}

\newcommand{\numHfourDoublesCount}{10}

\newcommand{\numHfourPqgMax}{1.037}
\newcommand{\numHfourPqgMin}{1.025}

\newcommand{\numMpThreeDevMax}{7.3\times10^{-8}}
\newcommand{\numMpThreeEthree}{-16.08}
\newcommand{\numMpThreeEtwo}{-41.51}
\newcommand{\numMpThreeGapMax}{6.9\times10^{-8}}
\newcommand{\numMpThreeLamMax}{0.4}
\newcommand{\numMpThreeLamMin}{0.1}
\newcommand{\numPyscfVersion}{2.14.0}
\newcommand{\numQuadsAbove}{82}
\newcommand{\numQuadsCount}{210}

\newcommand{\numReEMax}{3}
\newcommand{\numReEMin}{0.2}

\newcommand{\numTriplesCount}{120}

\newcommand{\numTriplesWithUnpartnered}{64}

\newcommand{\numLitBeMaxDev}{1}
\newcommand{\numLitLambdaMax}{10\,000}
\newcommand{\numLitLambdaMin}{0.1}
\newcommand{\numLitWaterHalf}{102}
\newcommand{\numLitWaterOne}{104}

\begin{document}
\title{Orbital sum rules for variational 2-RDM theory and third-order
M{\o}ller--Plesset exactness of the $T_2'$ condition}
\author{Maho Nakata}
\email{maho@riken.jp}
\affiliation{RIKEN Cluster for Pioneering Research, Wako, Saitama 351-0198, Japan}
\date{\today}
\begin{abstract}
M.~B.~Hastings (arXiv:2205.12325) showed that the variational two-electron
reduced density matrix method with the two-particle positivity conditions
($P$, $Q$, and $G$) does not generally reproduce second-order perturbation
theory, whereas a fragment of the three-particle positivity conditions does. In
the M{\o}ller--Plesset partition, second-order exactness rests on a
one-orbital sum rule: in the exact state, the second-order quasiparticle
occupation of each orbital equals the total weight of the double excitations
containing it. To second order, a relaxation reproduces the second-order (MP2)
energy for all orbital energies and couplings if and only if it bounds each such
occupation from below by this weight, evaluated with its own coherences. The
$P$, $Q$, and $G$ conditions enforce only a pair version of the rule, which
suffices when each orbital shares all its double excitations with a single
partner orbital; for linear H$_4$, their second-order coefficient is
\numHfourPqgMin--\numHfourPqgMax{} times that of MP2. The $T_2'$ condition of
Braams, Percus, and Zhao enforces the rule itself. With Hastings's
number-conserving construction, the $P$, $Q$, $G$, $T_2'$ relaxation at a fixed
number of electrons is exact through third order (MP3) for a gapped canonical
restricted Hartree--Fock reference in a finite basis, and its error per
noninteracting copy of a molecule is of fourth order, uniformly in the number of
copies. The $T_2$ condition without linear terms agrees numerically with MP2 and MP3 for linear
H$_4$ but does not imply the one-orbital sum rule: an exactly certified
counterexample with a shared high-lying orbital gives a bound below MP2.
\end{abstract}
\maketitle

\section{Introduction}

The variational determination of the 2-RDM under necessary
$N$-representability conditions yields a lower bound to the ground-state
energy.\cite{Coleman1963,Garrod1964,Erdahl1978,Nakata2001,Mazziotti2004PRL,Zhao2004,Mazziotti2012}
With the two-index conditions $P$, $Q$, and $G$ and the three-index conditions
$T_1$ and $T_2$,\cite{Erdahl1978,Zhao2004,Mazziotti2005,Mazziotti2006,Nakata2008}
the bound is often close to the full configuration interaction (FCI) energy
for molecules near their equilibrium geometries, whereas it is too low for
strongly correlated systems and dissociating molecules.

Hastings analyzed these
relaxations within the sum-of-squares (SoS) hierarchy\cite{Hastings2022} and
posed, for every such relaxation, the question whether the lower bound
reproduces weak-coupling perturbation theory. For fermions with
two-particle interactions, he showed that the $P$, $Q$, and $G$ conditions do not,
in general, reproduce the second-order energy, using a model of eight fermionic modes for
which the failure persists when the number of electrons is fixed. He further
showed that the full set of three-particle positivity conditions, ${}^3D$, ${}^3Q$, ${}^3E$, and
${}^3F$ in the notation of Mazziotti,\cite{Mazziotti2006} do reproduce the second-order energy and that a small fragment of them suffices. This fragment supplements the operators with
two creation or annihilation operators by a set of operators with three, whose
number grows only linearly with the number of modes, so that it may be
considerably less expensive than the full three-particle conditions. A
fragment of the same kind had previously been shown to approximate the
ground-state energy of the strongly interacting Sachdev--Ye--Kitaev model to
within a constant factor, which the $P$, $Q$, and $G$ conditions do not
achieve.\cite{HastingsODonnell2021} Hastings also
treated the primal problem perturbatively and derived, order by order, the
conditions that positive semidefiniteness of the reduced density matrices
imposes near the unperturbed solution.\cite{Hastings2023} In subsequent
work, he derived an analog of Wigner's $2n+1$ rule that determines the
order of the error of a given SoS ansatz (a choice of the operators whose
squares enter the sum), together with a self-consistent
perturbative construction of solutions to the dual problem, used it to show
that the third-order energy is reproduced by a fragment of the same kind, and
gave a form of the
construction that conserves the number of electrons.\cite{Hastings2024} He has
since extended the construction to Hamiltonians with strong density--density
interactions.\cite{Hastings2026} These results provide both a
precise criterion for the accuracy of 2-RDM methods at weak correlation and a
constructive route, through explicit dual certificates (lower-bound proofs,
Sec.~\ref{sec:relax}), to conditions that
satisfy it. Such certificates belong to the weighted sum-of-squares hierarchy
that Rubin and DePrince recently used to construct all two-body
$N$-representability witnesses; this hierarchy adds multiples of the
particle-number constraint to the sums of squares and contains the $P$, $Q$,
$G$, $T_1$, and $T_2'$ conditions as special cases.\cite{RubinDePrince2026}

The failure at second order had been apparent in earlier numerical work.
Nakata, Ehara, and Nakatsuji partitioned the Hamiltonian into the Fock
operator and a fluctuation potential multiplied by a parameter that controls
the strength of electron correlation, and they computed Be and H$_2$O with the
$P$, $Q$, and $G$ conditions for parameter values from \numLitLambdaMin{} to
\numLitLambdaMax.\cite{Nakata2002} For H$_2$O, the relaxation recovered
\numLitWaterHalf\% and \numLitWaterOne\% of the correlation energy at half and
full strength of the fluctuation potential, respectively, whereas for Be it
deviated by at most \numLitBeMaxDev\%. Juh\'asz and Mazziotti used the same
partition and observed that the $P$, $Q$, $G$ relaxation recovers more than
100\% of the correlation energy, with a fraction that is nearly independent of
the coupling parameter for each molecule; they attributed this constancy to the
nonperturbative character of the positivity conditions and used it to correct
the energy at full strength with a calculation at weak
coupling.\cite{JuhaszMazziotti2004} Here we relate the overestimate at weak
coupling to the second-order coefficient of the bound and to a sum rule obeyed
by the exact second-order state.

In this work, we restate Hastings's analysis, which is formulated for sums of
squares of fermionic operators, in the language of the fixed-$N$ 2-RDM and of
M{\o}ller--Plesset perturbation theory\cite{MollerPlesset1934} for a
closed-shell molecule, using the particle--hole formulation of many-body
perturbation theory (Sec.~\ref{sec:setting}). Our contribution consists of two
elements. The first is an identification: the operators of Hastings's
fragment and of his third-order construction are elements of the standard
$T_2'$ condition of Braams, Percus, and Zhao,\cite{BraamsPercusZhao2007} so
that his results apply to a relaxation that is already in use in quantum
chemistry. The second is an interpretation: the dual certificates are read as
sum rules that relate the occupations of the orbitals to the coherences
between the Hartree--Fock determinant and the doubly excited determinants,
and these sum rules state, in terms of quantities of the 1- and 2-RDMs, which
conditions reproduce the MP2 and MP3 energies and why the $P$, $Q$, and $G$
conditions do not. The results are the following.
\begin{enumerate}
\renewcommand{\labelenumi}{(\arabic{enumi})}
\item \emph{A sum-rule criterion for MP2.} We show that the exact state obeys a sum
rule at second order, namely, that the occupation of each orbital relative to
the Hartree--Fock determinant equals the total weight of the double
excitations that contain it, and that a relaxation reproduces MP2 if it
enforces this rule (Sec.~\ref{sec:tangent}).
\item \emph{A pair sum rule for the $P$, $Q$, and $G$ conditions.} We show
that these conditions enforce a weaker rule for pairs of orbitals and that
this rule suffices under a combinatorial condition on the double excitations;
in general, it does not suffice, as Hastings's eight-mode model shows
(Secs.~\ref{sec:pqg} and \ref{sec:fail}).
\item \emph{Hastings's fragment as elements of $T_2'$.} We show that
Hastings's fragment consists of elements of the $T_2'$ condition, so that the $P$, $Q$, $G$, and $T_2'$
conditions together reproduce MP2 for every closed-shell system with a gap
(Sec.~\ref{sec:t2p}).
\item \emph{Exactness of the $P$, $Q$, $G$, $T_2'$ relaxation through MP3.} We show that Hastings's
number-conserving third-order construction\cite{Hastings2024} lies in the
fixed-$N$ $T_2'$ condition (Proposition~\ref{prop:ph}), so that the fixed-$N$ $P$, $Q$, $G$, and
$T_2'$ relaxation is exact through third order in the M{\o}ller--Plesset
expansion for a canonical restricted Hartree--Fock reference with a gap in a
finite basis (Corollary~\ref{cor:mp3}). The construction is Hastings's; our
contribution is its identification with the standard $T_2'$ condition, which
requires the full $T_2'$ operator space, including monomials with repeated
indices (Sec.~\ref{sec:relax}). We
confirm the result numerically for linear H$_4$, whose third-order energy does
not vanish (Sec.~\ref{sec:numerics}).
\item \emph{Additivity for noninteracting copies.} We show that,
for noninteracting copies of a molecule at a fixed total number of electrons,
the same certificate gives an energy that is additive through third order, with an
error of fourth order per copy that is uniform in the number of copies
(Corollary~\ref{cor:uniform}).
\item \emph{Weaker sum rules for $T_2$.} The third-order result concerns
$T_2'$; it is not established for $T_2$. For the $T_2$ condition without the
linear terms of $T_2'$ (its one-index operators, Sec.~\ref{sec:relax}), we derive weaker sum rules and give numerical evidence
that it reproduces MP2 for the molecular and lattice models studied. We also
show, by an explicit counterexample certified in exact arithmetic, that it does
not imply the one-orbital sum rule in general and that the second-order
coefficient of its bound can fall below that of MP2 (Sec.~\ref{sec:t2}).
\end{enumerate}
In summary, the sum-of-squares constructions are Hastings's; their
identification with the standard $T_2'$ condition and their interpretation as
orbital sum rules are the contributions of this paper.

The remainder of this paper is organized as follows.
Section~\ref{sec:setting} reduces the problem to a quasiparticle Hamiltonian,
and Sec.~\ref{sec:tangent} introduces the second-order tangent problem and the
sum rule. Sections~\ref{sec:pqg} and \ref{sec:fail} treat the $P$, $Q$, and $G$
conditions, and Sec.~\ref{sec:t2p} the $T_2'$ condition; Sec.~\ref{sec:numerics}
tests its third-order exactness numerically, and Sec.~\ref{sec:t2} treats the
$T_2$ condition.
Throughout, we distinguish results proved here, results taken from the
literature, numerical observations, and open questions;
Table~\ref{tab:status} summarizes them.

\section{Setting}\label{sec:setting}

\subsection{Hamiltonian and notation}
We use a finite orthonormal basis of real spin orbitals $p,q,r,s$ and write
\begin{equation}
  H=\sum_{pq}h_{pq}a_p^\dagger a_q+\tfrac14\sum_{pqrs}\ev{pq\|rs}\,a_p^\dagger a_q^\dagger a_s a_r,
\end{equation}
with $\ev{pq\|rs}=\ev{pq|rs}-\ev{pq|sr}$. The first-order RDM is
$\gamma^p_q=\ev{a_p^\dagger a_q}$ with $\operatorname{Tr}\gamma=N$, and the 2-RDM is
\begin{equation}
  \Gamma^{pq}_{rs}=\tfrac12\ev{a_p^\dagger a_q^\dagger a_s a_r},\qquad
  \sum_{pq}\Gamma^{pq}_{pq}=\frac{N(N-1)}{2}.
\end{equation}
Occupied orbitals of the RHF determinant $|\HF\rangle$ are denoted by
$i,j$ and virtual orbitals by $a,b$. Following Shavitt and Bartlett
(Sec.~3.5 of Ref.~\citenum{ShavittBartlett2009}), we take as the zeroth-order
Hamiltonian the diagonal one-electron operator
\begin{equation}
  \begin{aligned}
  F&=\sum_p\varepsilon_p a_p^\dagger a_p,\qquad \varepsilon_p=f_{pp},\\
  f_{pq}&=h_{pq}+\sum_i\ev{pi\|qi},
  \end{aligned}
  \label{eq:fock}
\end{equation}
where $f_{pq}$ is the Fock matrix and the orbital energies $\varepsilon_p$ are
its diagonal elements. For canonical Hartree--Fock orbitals, which we use
throughout, $f_{pq}=\varepsilon_p\delta_{pq}$ and $\varepsilon_a>\varepsilon_i$.
The perturbation is
\begin{equation}
  H-F=\sum_{pq}(h_{pq}-\varepsilon_p\delta_{pq})\,a_p^\dagger a_q
     +\tfrac14\sum_{pqrs}\ev{pq\|rs}\,a_p^\dagger a_q^\dagger a_s a_r,
  \label{eq:perturbation}
\end{equation}
and we consider the M{\o}ller--Plesset partition
\begin{equation}
  H(\lambda)=F+\lambda(H-F),
  \label{eq:partition}
\end{equation}
whose exact ground-state energy is
\begin{equation}
  E(\lambda)=E_0+\lambda E_1+\lambda^2E_2+\lambda^3E_3+O(\lambda^4),
  \label{eq:exactexpansion}
\end{equation}
where $E_2$ is the MP2 correlation energy and $E_3$ the third-order
M{\o}ller--Plesset energy, and we examine whether the lower bound $E_C(\lambda)$
of a relaxation $C$ has the same expansion through $\lambda^2$
(Secs.~\ref{sec:tangent}--\ref{sec:t2p}) and through $\lambda^3$
(Corollary~\ref{cor:mp3}). The symbols are summarized in Sec.~\suppref{app:symbols} of the supplementary material.

\subsection{Positivity conditions}\label{sec:degree}
We classify the $N$-representability conditions as (2,$q$)-positivity
conditions:\cite{ErdahlJin2000,Mazziotti2012PRA} conditions on the 2-RDM that
follow from $\ev{O^\dagger O}\ge0$ for operators $O$ that contain up to $q$
creation and annihilation operators. The (2,2)-positivity conditions are $P$,
$Q$, and $G$, for $O=\sum_{pq}c_{pq}a_pa_q$, $\sum_{pq}c_{pq}a_p^\dagger a_q^\dagger$,
and $\sum_{pq}c_{pq}a_p^\dagger a_q$, together with $D_1$ and $Q_1$ for linear
$O$ (Sec.~\ref{sec:relax}); they involve only the 1- and 2-RDM. The
(2,3)-positivity conditions use cubic $O$, whose expectation values involve
the 3-RDM; the three-index conditions $T_1$, $T_2$, and $T_2'$ combine them so
that the 3-RDM cancels and only the 2-RDM is constrained. In the
sum-of-squares language of Hastings,\cite{Hastings2022} (2,2)- and
(2,3)-positivity correspond to degrees four and six. Hastings's fragment
belongs to (2,3)-positivity but uses only a number of cubic operators
proportional to the number of orbitals.

\subsection{Particles and holes}\label{sec:qp}
We use the particle--hole formulation of many-body perturbation theory and
coupled-cluster theory in the conventions of Shavitt and Bartlett (Sec.~3.4 of
Ref.~\citenum{ShavittBartlett2009}). The Hartree--Fock determinant
$|\HF\rangle$ serves as the Fermi vacuum. The occupied spin orbitals
$i,j,k,l$ are the hole states, the virtual spin orbitals $a,b,c,d$ are the
particle states, and $p,q,r,s$ denote either. An electron excited into a
virtual orbital $a$ is a particle, and the vacancy that it leaves in an
occupied orbital $i$ is a hole; we refer to both as quasiparticles. We
distinguish the electron creation and annihilation operators $a_p^\dagger$
and $a_p$ from the pseudo-creation and pseudo-annihilation operators
$\psi_p^\dagger$ and $\psi_p$ of Ref.~\citenum{ShavittBartlett2009}, which we
call quasiparticle creators and annihilators:
\begin{equation}
  \psi_a=a_a,\quad\psi_a^\dagger=a_a^\dagger,\qquad
  \psi_i=a_i^\dagger,\quad\psi_i^\dagger=a_i .
  \label{eq:qpops}
\end{equation}
Thus, $\psi_i^\dagger$ creates a vacancy in $i$ and $\psi_i$ removes it,
whereas $\psi_a^\dagger$ and $\psi_a$ are the ordinary operators of a particle
state. The operators $\psi_p$ obey the same anticommutation relations as the
electron operators, and every quasiparticle annihilator gives zero on the
Fermi vacuum, $\psi_p|\HF\rangle=0$, because it would remove an electron from
an empty virtual orbital or add one to a filled occupied orbital. The
quasiparticle numbers
\begin{equation}
  q_p=\psi_p^\dagger\psi_p,\qquad q_a=n_a,\qquad q_i=1-n_i ,
\end{equation}
where $n_p=a_p^\dagger a_p$, count the electrons excited into $a$ and the
vacancies left in $i$, respectively. All $q_p$ vanish for $|\HF\rangle$ and are
nonnegative in any state, so $\ev{q_p}$ measures how far a state departs from
the Hartree--Fock determinant in orbital $p$.

An excitation $i\to a$ costs $\varepsilon_a-\varepsilon_i$, and it is
convenient to divide this cost between the particle and the hole. Because
every excited electron leaves a hole, $\sum_aq_a=\sum_iq_i$ at fixed $N$, and
$F$ may be shifted by $\mu(\Nop-N)$, with a chemical potential $\mu$, where $\Nop=\sum_pa_p^\dagger a_p$ is the
number operator (the only operator written with a hat), for any $\mu$ without
changing any
excitation energy. With $\mu$ in the HOMO--LUMO gap, the operator identity
\begin{equation}
  \begin{aligned}
  F-\mu(\Nop-N)&=\sum_i\varepsilon_i+\sum_p E_p q_p,\\
  E_a&=\varepsilon_a-\mu>0,\qquad E_i=\mu-\varepsilon_i>0,
  \end{aligned}
  \label{eq:qp}
\end{equation}
holds, so that, at fixed $N$, every particle and every hole carries a positive
energy and the excitation $i\to a$ costs $E_a+E_i=\varepsilon_a-\varepsilon_i$.
In a relaxation, the shift has zero expectation value by the trace condition
$\operatorname{Tr}\gamma=N$ (Sec.~\ref{sec:relax}). The value of
$\mu$ does not affect any physical quantity; Sec.~\suppref{s:sec:hastings} uses it as a
free parameter.

We denote by $\{\cdots\}$ the normal product relative to the Fermi vacuum $|\HF\rangle$:
after the electron operators are expressed by Eq.~\eqref{eq:qpops}, all
$\psi^\dagger$ are placed to the left of all $\psi$, with the sign of the
permutation, so that $\ev{\HF|\{\cdots\}|\HF}=0$. The anticommutator of
two operators is written $\{A,B\}=AB+BA$; the comma distinguishes it from a
normal product. Normal ordering of
Eq.~\eqref{eq:perturbation} produces the one-body part
$\sum_{pq}(f_{pq}-\varepsilon_p\delta_{pq})\{a_p^\dagger a_q\}$, which vanishes
for canonical Hartree--Fock orbitals, so that
\begin{equation}
  \begin{aligned}
  H-F&=E_1+\tfrac14\sum_{pqrs}\ev{pq\|rs}\{a_p^\dagger a_q^\dagger a_sa_r\},\\
  E_1&=-\tfrac12\sum_{ij}\ev{ij\|ij}.
  \end{aligned}
  \label{eq:normalorder}
\end{equation}
Here and below, sums over the indices $i,j,k,l$ and $a,b,c,d$ are
unrestricted. Expressed in
quasiparticle operators by Eq.~\eqref{eq:qpops}, each normal product in
Eq.~\eqref{eq:normalorder} has four factors. Following
Hastings,\cite{Hastings2023} we collect the terms with $m$ quasiparticle creators
$\psi^\dagger$ and $n$ annihilators $\psi$ into $V_{m,n}$:
\begin{equation}
  \tfrac14\sum_{pqrs}\ev{pq\|rs}\{a_p^\dagger a_q^\dagger a_sa_r\}
  =V_{4,0}+V_{0,4}+\underbrace{V_{2,2}+V_{3,1}+V_{1,3}}_{W}.
  \label{eq:split}
\end{equation}
Because $\psi^\dagger$ is $a_a^\dagger$ for a virtual orbital and $a_i$ for an
occupied one, the only terms with four creators are the double excitations,
\begin{equation}
  \begin{aligned}
  V_{4,0}&=\tfrac14\sum_{ijab}\ev{ab\|ij}\Adag{ij}{ab},\\
  \Adag{ij}{ab}&=a_a^\dagger a_b^\dagger a_ja_i
  =\psi_a^\dagger\psi_b^\dagger\psi_j^\dagger\psi_i^\dagger,
  \end{aligned}
\end{equation}
where $\Adag{ij}{ab}$ is the coupled-cluster doubles operator, antisymmetric
under $i\leftrightarrow j$ and $a\leftrightarrow b$; $V_{0,4}=V_{4,0}^\dagger$
contains the de-excitations $\Aop{ij}{ab}$. The remaining terms form $W$:
$V_{2,2}$ contains the particle--particle, hole--hole, and particle--hole
scattering terms, and $V_{3,1}$ and $V_{1,3}=V_{3,1}^\dagger$ create three
quasiparticles and annihilate one, or the reverse. Every term of $W$ has at
least one quasiparticle creator on the left and one annihilator on the right,
so that $W|\HF\rangle=0$ and $\langle\HF|W=0$.
With the energy denominator and the first-order amplitude
\begin{equation}
  \varepsilon_{ij}^{ab}=\varepsilon_i+\varepsilon_j-\varepsilon_a-\varepsilon_b,\qquad
  t_{ij}^{ab}=\frac{\ev{ab\|ij}}{\varepsilon_{ij}^{ab}},
  \label{eq:amplitude}
\end{equation}
the first-order wave function is $\tfrac14\sum_{ijab}t_{ij}^{ab}\Phi_{ij}^{ab}$,
where $\Phi_{ij}^{ab}=\Adag{ij}{ab}|\HF\rangle$, and the second-order energy is
the familiar MP2 expression
\begin{equation}
  E_2=\tfrac14\sum_{ijab}\ev{ij\|ab}\,t_{ij}^{ab}
     =\tfrac14\sum_{ijab}\frac{\ev{ab\|ij}^2}{\varepsilon_{ij}^{ab}}.
\end{equation}
The third-order energy is likewise given by the first-order amplitudes alone,
\begin{equation}
  \begin{aligned}
  E_3={}&\tfrac18\sum_{ijabcd}t_{ij}^{ab}\ev{ab\|cd}t_{ij}^{cd}
        +\tfrac18\sum_{ijklab}t_{ij}^{ab}\ev{kl\|ij}t_{kl}^{ab}\\
       &+\sum_{ijkabc}t_{ij}^{ab}\ev{kb\|cj}t_{ik}^{ac},
  \end{aligned}
  \label{eq:e3}
\end{equation}
where the three sums are the particle--particle, hole--hole, and
particle--hole terms; they correspond to the three diagrams of the canonical
Hartree--Fock case in Fig.~5.1 of Ref.~\citenum{ShavittBartlett2009}.
Sums that are centered on one orbital run over distinct double excitations:
$\sum_{(ij,ab)\ni p}$ denotes a sum over the double excitations $ij\to ab$,
each counted once, whose four spin orbitals include $p$, and
$\sum_{(ij,ab)\ni p,q}$ a sum over those that include both $p$ and $q$. For an
array $x_{ij}^{ab}$ that is antisymmetric in $ij$ and in $ab$, such as
$t_{ij}^{ab}$, we write
\begin{equation}
  \begin{aligned}
  w_p(x)&=\sum_{(ij,ab)\ni p}\big(x_{ij}^{ab}\big)^2\\
  &=\begin{cases}
  \tfrac12\sum_{ijb}\big(x_{ij}^{ab}\big)^2, & p=a\ \text{virtual},\\[2pt]
  \tfrac12\sum_{jab}\big(x_{ij}^{ab}\big)^2, & p=i\ \text{occupied},
  \end{cases}
  \end{aligned}
  \label{eq:weight}
\end{equation}
and $w_{pq}(x)=\sum_{(ij,ab)\ni p,q}(x_{ij}^{ab})^2$ for the excitations that
contain both $p$ and $q$ (explicit forms in Sec.~\suppref{s:sec:setting} of the supplementary
material). The weight $w_p(t)$ is the probability, at second order, that
orbital $p$ takes part in a double excitation. Because each double excitation contains four orbitals,
$\sum_pE_pw_p(x)=\tfrac14\sum_{ijab}|\varepsilon_{ij}^{ab}|(x_{ij}^{ab})^2$. In terms of the quasiparticle energies of
Eq.~\eqref{eq:qp}, $-\varepsilon_{ij}^{ab}=E_i+E_j+E_a+E_b>0$. Because
$W|\HF\rangle=0$, the terms of $W$ do not contribute to $E_2$; they are treated
in Sec.~\ref{sec:reduction}.

In the familiar language of M{\o}ller--Plesset theory, the first-order wave
function contains only double excitations: single excitations are absent by
Brillouin's theorem, and a two-particle operator cannot reach triple or
quadruple excitations from $|\HF\rangle$. Consequently, the coherences
$\ev{\Adag{ij}{ab}}$ between $|\HF\rangle$ and the doubly excited determinants
are of first order, whereas the occupations of the virtual orbitals and the
vacancies of the occupied orbitals, which are quadratic in the first-order
wave function, are of second order. The terms of $W$ act on the first-order
wave function. The term $V_{2,2}$ scatters the double excitations among
themselves and yields the particle--particle, hole--hole, and particle--hole
terms of the MP3 energy, Eq.~\eqref{eq:e3}, $E_3=\ev{\Psi_1|V_{2,2}|\Psi_1}$ with
$\Psi_1=\tfrac14\sum_{ijab}t_{ij}^{ab}\Phi_{ij}^{ab}$. The terms $V_{1,3}$,
$V_{3,1}$, and $V_{4,0}$ turn the double excitations into the single, triple,
and quadruple excitations of the second-order wave function, which first
contribute to the fourth-order energy $E_4$.

\subsection{Reduction to double excitations}\label{sec:reduction}
By Eqs.~\eqref{eq:qp}, \eqref{eq:normalorder}, and \eqref{eq:split}, the
partition of Eq.~\eqref{eq:partition} reads, at fixed $N$,
\begin{equation}
  \begin{aligned}
  H(\lambda)={}&\underbrace{E_{\HF}(\lambda)}_{\text{HF energy}}
  +\underbrace{\sum_p E_p q_p}_{\text{quasiparticle energies}}\\
  &+\lambda\underbrace{\tfrac14\sum_{ijab}\ev{ab\|ij}\big(\Adag{ij}{ab}+\Aop{ij}{ab}\big)}_{\text{double excitations}}
  +\lambda W,
  \end{aligned}
  \label{eq:hred}
\end{equation}
where $E_{\HF}(\lambda)=E_0+\lambda E_1=\ev{\HF|H(\lambda)|\HF}$ is the
Hartree--Fock energy, $E_0=\sum_i\varepsilon_i$, and $W$ is defined in
Eq.~\eqref{eq:split}. Because
$E_{\HF}(\lambda)=\ev{\HF|F|\HF}+\lambda\ev{\HF|H-F|\HF}$, it is the sum of
the M{\o}ller--Plesset expansion through first order, and the correlation
energy begins at second order. The double excitations are the only terms that determine
$E_2$, as in MP2. We call the sum of the second and third terms the doubles-only Hamiltonian,
\begin{equation}
  \begin{aligned}
  H_{\mathrm d}(\lambda)&=\sum_pE_pq_p
     +\tfrac14\lambda\sum_{ijab}\ev{ab\|ij}\big(\Adag{ij}{ab}+\Aop{ij}{ab}\big)\\
  &=\sum_pE_pq_p+\lambda\big(V_{4,0}+V_{0,4}\big),
  \end{aligned}
  \label{eq:hd}
\end{equation}
so that $H(\lambda)=E_{\HF}(\lambda)+H_{\mathrm d}(\lambda)+\lambda W$ at fixed
$N$.
Hastings showed that terms such as $W$ lower the bound only at $O(\lambda^3)$
(Lemma~1 of Ref.~\citenum{Hastings2022}); Lemma~\ref{lem:reduction} below gives
both directions for every relaxation that contains the $P$, $Q$, and $G$
conditions: the bounds for
$H(\lambda)-E_{\HF}(\lambda)$ and $H_{\mathrm d}(\lambda)$ differ only at
$O(\lambda^3)$. The second-order analysis and certificates of
Secs.~\ref{sec:tangent}--\ref{sec:t2} are therefore constructed for
$H_{\mathrm d}(\lambda)$; a remainder that annihilates $|\HF\rangle$ and is
multiplied by $\lambda^2$ changes the bound only at higher order by the same
lemma. Statements about the third-order coefficient, including
Corollary~\ref{cor:mp3}, concern the full $H(\lambda)$, with $W$ retained.
Both the success and the failure to reproduce MP2 carry over between the two
Hamiltonians. For H$_4$, both
are also computed directly.

\section{Relaxations and the tangent problem}\label{sec:tangent}

This section reduces the question whether a relaxation reproduces MP2 to a
condition on the relaxation, in the following steps.
\begin{enumerate}
\renewcommand{\labelenumi}{(\arabic{enumi})}
\item \emph{Relaxations and certificates} (Sec.~\ref{sec:relax}). A relaxation
replaces the $N$-electron state by RDMs that satisfy positivity conditions,
and its lower bounds are proved by certificates; constants in the operators of
a certificate are admissible at fixed $N$ (Lemma~\ref{lem:identity}).
\item \emph{Reduction} (Lemma~\ref{lem:reduction}). The terms $W$ do not affect
the second-order coefficient, the zeroth- and first-order coefficients are
exact for every relaxation that contains PQG, and, at the optimum, the
occupations are of second order and the coherences of first order. Whether
the second-order coefficient equals $E_2$ is decided by steps (3)--(6).
\item \emph{Tangent problem} (Sec.~\ref{sec:tp}). The second-order coefficient
is the minimum of a cost, the occupations $\nu_p$, minus a gain, the
coherences $c_{ij}^{ab}$, over the second-order data of feasible RDMs,
Eq.~\eqref{eq:tangent}.
\item \emph{Sum rule} (Sec.~\ref{sec:sumrulesec}). The exact state has
$c=t$ and obeys the one-orbital sum rule: the occupation of each orbital equals
the total weight of the double excitations that contain it.
\item \emph{Positivity at second order} (Sec.~\ref{sec:lemma},
Lemma~\ref{lem:schur}). Positive semidefiniteness bounds the occupations from
below by the squared coherences; which bounds arise depends on which operators
appear together in the matrices of the relaxation.
\item \emph{Criterion} (Sec.~\ref{sec:criterion}). A relaxation reproduces MP2
if it enforces the sum rule and, for all orbital energies and couplings, only
if; a relaxation can fall below MP2 only if it allows coherences without the
occupations that compensate for them.
\end{enumerate}
The remaining sections determine which conditions enforce the sum rule: the
$P$, $Q$, and $G$ conditions enforce only a pair rule
(Secs.~\ref{sec:pqg} and \ref{sec:fail}), the $T_2'$ condition enforces the
one-orbital rule and yields exactness through MP3 (Secs.~\ref{sec:t2p} and
\ref{sec:numerics}), and the $T_2$ condition enforces weaker rules
(Sec.~\ref{sec:t2}).

\subsection{Relaxations}\label{sec:relax}
For a relaxation, $\ev{O}$ denotes the linear function of $(\gamma,\Gamma)$
obtained by normal ordering $O$ and replacing $\ev{a_p^\dagger a_q}$ by
$\gamma^p_q$ and $\ev{a_p^\dagger a_q^\dagger a_sa_r}$ by $2\Gamma^{pq}_{rs}$; it
need not arise from an $N$-electron state. A relaxation is defined by linear spaces of operators $X$ and the conditions
$\ev{X^\dagger X}\ge0$, or $\ev{X^\dagger X+XX^\dagger}\ge0$ for the
three-index conditions, together with the fixed-$N$ conditions
$\operatorname{Tr}\gamma=N$ and
$\sum_r\ev{a_p^\dagger a_r^\dagger a_r a_q}=(N-1)\gamma^p_q$.
The spaces are spanned by $a_p$ ($D_1$), $a_p^\dagger$ ($Q_1$),
$a_pa_q$ ($P$), $a_p^\dagger a_q^\dagger$ ($Q$), $a_p^\dagger a_q$ ($G$),
$a_pa_qa_r$ ($T_1$), and $a_p^\dagger a_q^\dagger a_r$ ($T_2$), with general
orbitals $p,q,r$. The $T_2$
space includes the monomials with $r\in\{p,q\}$ (repeated indices). We use PQG to denote the
conditions $D_1$, $Q_1$, $P$, $Q$, and $G$ together with the fixed-$N$
conditions. The $T_2'$ condition of Braams, Percus, and
Zhao\cite{BraamsPercusZhao2007} reads
\begin{equation}
  \ev{(A+L)^\dagger(A+L)}+\ev{AA^\dagger}\ge0
  \label{eq:t2p}
\end{equation}
for all $A$ in the span of $a_p^\dagger a_qa_r$ and all $L$ in the span of
$a_s$. Its one-index operators $L$ are the linear terms of $T_2'$. In matrix form, it is the $T_2$ matrix bordered by a block that couples
to the one-index operators, with the 1-RDM in the corner (Eqs.~(4)--(6) of
Ref.~\citenum{BraamsPercusZhao2007}). Setting $L=0$ yields $T_2$, so
PQG$+T_2'$ is at least as strong as PQG$+T_2$.

Lower bounds in this paper are proved by certificates. A relaxation gives
$E_C\ge E_\ast$ if $H-E_\ast$ is a sum of terms whose expectation values are
nonnegative under the conditions, plus multiples of the fixed-$N$ equalities;
we call such a decomposition a certificate (a dual certificate in the
language of semidefinite programming). It is complementary to the variational principle: instead of an upper bound from a trial
state, it gives a lower bound valid for every RDM that satisfies the
conditions. Certificates often need squares of operators such as $1-n_i$, a
number plus a one-body operator, which is not literally an element of the $G$
space. The next lemma shows that such constants are allowed at fixed $N$,
because a constant can be replaced by $\Nop/N$.

\begin{lemma}\label{lem:identity}
Let $X$ be in the span of $a_p^\dagger a_q$, and let $\alpha$ be a number. For every
$(\gamma,\Gamma)$ that satisfies the fixed-$N$ conditions with $N\ge1$,
$\ev{(\alpha+X)^\dagger(\alpha+X)}=\ev{(\alpha\Nop/N+X)^\dagger(\alpha\Nop/N+X)}$, where
$\Nop=\sum_r a_r^\dagger a_r$. Hence, the $G$ condition implies
$\ev{(\alpha+X)^\dagger(\alpha+X)}\ge0$.
\end{lemma}
\begin{proof}[Proof sketch]
The contraction condition gives $\ev{\Nop a_p^\dagger a_q}=N\gamma^p_q$ and
$\ev{\Nop^2}=N^2$, so the two quadratic forms agree term by term
(Sec.~\suppref{s:sec:identity}).
\end{proof}

The following lemma shows that $W$ does not affect the second-order energy of a
relaxation. For a physical state, this follows from $W|\HF\rangle=0$ by
ordinary perturbation theory: because $W$ is Hermitian, also
$\langle\HF|W=0$, so a wave function
$\Psi=|\HF\rangle+\lambda\Psi_1+O(\lambda^2)$ gives
$\langle\Psi|W|\Psi\rangle=\lambda^2\langle\Psi_1|W|\Psi_1\rangle+O(\lambda^3)$,
which is of the same order as the number of quasiparticles in $\Psi$, and
$\lambda\ev{W}$ enters the energy only at third order, as the MP3 energy
$\lambda^3E_3$. The optimum of a
relaxation, however, is an RDM that need not arise from an $N$-electron state.
No wave function $\Psi_1$ is then available, the argument above does not
apply, and the same conclusion must be derived from the positivity conditions
of PQG alone. The lemma does so for every operator $R$ that annihilates
$|\HF\rangle$. Let $\eta=\sum_p\ev{q_p}$ denote the total quasiparticle
number, which vanishes for $|\HF\rangle$ and measures the departure from it;
it replaces the norm of $\lambda\Psi_1$. The idea is to show that both
$\ev{R}$ and the energy gained from the double excitations are controlled by
$\eta$, but at different orders. Every term of $R$ contains at least one quasiparticle creator and at least
one quasiparticle annihilator (Table~\ref{tab:types}), so it can be written as
$X^\dagger Y$
with $X$ and $Y$ each ending in an annihilator, and the PQG conditions bound
$|\ev{R}|$ linearly by occupations, that is, by $\eta$. A coherence
$\ev{\Adag{ij}{ab}}$ consists of creators only and is bounded only by
$\eta^{1/2}$.

\begin{table}
\caption{Products of at most four creation and annihilation operators that
conserve the number of electrons, written with quasiparticle and electron operators
and classified by the numbers $m$ of quasiparticle creators and $n$ of
quasiparticle annihilators; by
Eq.~\eqref{eq:qpops}, $a_a^\dagger$ and $a_i$ are quasiparticle creators, and
$a_a$ and $a_i^\dagger$ are quasiparticle annihilators. Quasiparticle annihilators
give zero on $|\HF\rangle$ (Sec.~\ref{sec:qp}). A Hermitian operator
$R$ with $R|\HF\rangle=0$ (Lemma~\ref{lem:reduction}) contains only the types
with $m\ge1$ and $n\ge1$: terms with $n=0$ do not annihilate $|\HF\rangle$,
and terms with $m=0$ are excluded because their adjoints have $n=0$. The last
column gives the corresponding part of the two-particle term of $H-F$ in
Eq.~\eqref{eq:split}; odd degrees do not conserve the number of electrons.}
\label{tab:types}
\begin{tabular}{ccccc}
\toprule
$(m,n)$ & Quasiparticles & Electrons & In $R$ & In $H-F$ \\
\midrule
$(1,1)$ & $\psi_a^\dagger\psi_b$ & $a_a^\dagger a_b$ & yes & --- \\
$(2,2)$ & $\psi_a^\dagger\psi_b^\dagger\psi_d\psi_c$ & $a_a^\dagger a_b^\dagger a_da_c$ & yes & $V_{2,2}$ \\
$(3,1)$ & $-\psi_a^\dagger\psi_b^\dagger\psi_i^\dagger\psi_c$ & $a_a^\dagger a_b^\dagger a_ca_i$ & yes & $V_{3,1}$ \\
$(1,3)$ & $-\psi_c^\dagger\psi_i\psi_b\psi_a$ & $a_i^\dagger a_c^\dagger a_ba_a$ & yes & $V_{1,3}$ \\
\midrule
$(0,0)$ & $1$ & $1$ & no & --- \\
$(2,0)$ & $\psi_a^\dagger\psi_i^\dagger$ & $a_a^\dagger a_i$ & no & --- \\
$(4,0)$ & $\psi_a^\dagger\psi_b^\dagger\psi_j^\dagger\psi_i^\dagger$ & $a_a^\dagger a_b^\dagger a_ja_i$ & no & $V_{4,0}$ \\
$(0,2)$ & $\psi_i\psi_a$ & $a_i^\dagger a_a$ & no & --- \\
$(0,4)$ & $\psi_i\psi_j\psi_b\psi_a$ & $a_i^\dagger a_j^\dagger a_ba_a$ & no & $V_{0,4}$ \\
\bottomrule
\end{tabular}
\end{table}

\begin{lemma}\label{lem:reduction}
(i) Let $R$ be a Hermitian operator of degree at most four that conserves the
number of electrons and satisfies $R|\HF\rangle=0$. Then there is a constant
$\beta_R$ such that $|\ev{R}|\le \beta_R\,\eta$ for every $(\gamma,\Gamma)$ that
satisfies the PQG conditions. (ii) Let $H_{\mathrm d}(\lambda)$ be the
doubles-only Hamiltonian of Eq.~\eqref{eq:hd}, and let
$C$ be a relaxation that contains PQG. For $R$ as in (i), the minimizers of
$\ev{H_{\mathrm d}(\lambda)}$ and of $\ev{H_{\mathrm d}(\lambda)+\lambda R}$
over $C$ satisfy $\eta=O(\lambda^2)$, and the two minima differ by
$O(|\lambda|^3)$.
\end{lemma}
\begin{proof}[Proof sketch]
(i) Every term of $R$ contains at least one quasiparticle creator and at
least one annihilator (Table~\ref{tab:types}). Up to sign, it can therefore be
written as $X^\dagger Y$, where $X$ and $Y$ each end in a quasiparticle
annihilator; for example,
\begin{equation}
  \psi_p^\dagger\psi_q^\dagger\psi_r^\dagger\psi_s
  =(\psi_q\psi_p)^\dagger(\psi_r^\dagger\psi_s).
\end{equation}
Because the term conserves the number of electrons, $X$ and $Y$ are rows of
the same positive semidefinite matrix: $\gamma$ or $1-\gamma$ for a term of
degree two, and $P$, $Q$, or $G$ for a term of degree four. Its $2\times2$
principal submatrix on $X$ and $Y$ is positive semidefinite, and its
determinant gives the Cauchy--Schwarz inequality
\begin{equation}
  |\ev{X^\dagger Y}|\le\ev{X^\dagger X}^{1/2}\ev{Y^\dagger Y}^{1/2}
  \le\tfrac12\big(\ev{X^\dagger X}+\ev{Y^\dagger Y}\big).
  \label{eq:cs}
\end{equation}
The diagonal elements on the right are small because $X$ ends in an
annihilator $\psi_p$: $\ev{X^\dagger X}$ is $\ev{q_p}$, $\ev{q_pq_q}$, or
$\ev{q_p(1-q_q)}$, for example
$\ev{(\psi_q\psi_p)^\dagger\psi_q\psi_p}=\ev{q_pq_q}$, and each of these lies
between $0$ and $\ev{q_p}$ by the diagonal elements of $P$, $Q$, and $G$. The
same holds for $Y$. Summing over the terms of $R$ gives $|\ev{R}|\le\beta_R\eta$,
with $\beta_R$ the sum of the absolute values of the coefficients. In
contrast, a coherence $\Adag{ij}{ab}=X^\dagger Y$ with $X=\psi_b\psi_a$ and
$Y=\psi_j^\dagger\psi_i^\dagger$ has a factor $Y$ that ends in creators, and
$\ev{Y^\dagger Y}=\ev{(1-q_i)(1-q_j)}$ is close to one; the same inequality
gives only
$|\ev{\Adag{ij}{ab}}|^2\le\ev{q_aq_b}\ev{(1-q_i)(1-q_j)}\le\eta$.

(ii) For a real RDM, $\ev{\Aop{ij}{ab}}=\ev{\Adag{ij}{ab}}$, and
Eq.~\eqref{eq:hd} gives
\begin{equation}
  \begin{aligned}
  \ev{H_{\mathrm d}(\lambda)+\lambda R}
  ={}&\sum_pE_p\ev{q_p}
   +\tfrac12\lambda\sum_{ijab}\ev{ab\|ij}\ev{\Adag{ij}{ab}}\\
   &+\lambda\ev{R}.
  \end{aligned}
  \label{eq:hdR}
\end{equation}
We bound the three terms separately. The first term is the cost of the
quasiparticles: because $\ev{q_p}\ge0$, it is at least $E_{\min}\eta$, where
$E_{\min}=\min_pE_p>0$. The second term is the energy gained through the
coherences: because $|\ev{\Adag{ij}{ab}}|\le\eta^{1/2}$ by the last
inequality of (i), it is at least $-\beta_V|\lambda|\eta^{1/2}$, where
$\beta_V=\tfrac12\sum_{ijab}|\ev{ab\|ij}|$. The third term is at least
$-\beta_R|\lambda|\eta$ by (i). Hence,
\begin{equation}
  \ev{H_{\mathrm d}(\lambda)+\lambda R}
  \ge(E_{\min}-\beta_R|\lambda|)\,\eta-\beta_V|\lambda|\,\eta^{1/2}.
  \label{eq:hdRbound}
\end{equation}
The cost is linear in $\eta$, whereas the gain grows only as $\eta^{1/2}$;
this difference fixes the orders. The Hartree--Fock RDM is feasible and gives
zero for all three terms, so the minimum is at most zero, and every
minimizer satisfies $(E_{\min}-\beta_R|\lambda|)\eta\le \beta_V|\lambda|\eta^{1/2}$. Dividing
by $\eta^{1/2}$ (if $\eta>0$) and squaring gives
\begin{equation}
  \eta\le\bigg(\frac{\beta_V|\lambda|}{E_{\min}-\beta_R|\lambda|}\bigg)^2
  \qquad\text{for }|\lambda|<E_{\min}/\beta_R .
\end{equation}
Thus, $\eta=O(\lambda^2)$; with $R=0$, the same argument applies to
$\ev{H_{\mathrm d}(\lambda)}$. By (i), the term $\lambda\ev{R}$ is then at most
$\beta_R|\lambda|\eta=O(|\lambda|^3)$ at either minimizer. Evaluating
$\ev{H_{\mathrm d}(\lambda)+\lambda R}$ at the minimizer of
$\ev{H_{\mathrm d}(\lambda)}$, and vice versa, shows that the two minima differ by
at most $\beta_R|\lambda|$ times the larger of the two values of $\eta$, which is
$O(|\lambda|^3)$. The full proof is in Sec.~\suppref{s:sec:reduction}.
\end{proof}
We apply Lemma~\ref{lem:reduction} to the Hamiltonian of the
M{\o}ller--Plesset partition in three steps. First, at fixed $N$,
$H(\lambda)=E_{\HF}(\lambda)+H_{\mathrm d}(\lambda)+\lambda W$ by
Eqs.~\eqref{eq:hred} and \eqref{eq:hd}. The term $E_{\HF}(\lambda)$ is a multiple of the
identity operator, so its expectation value is the same for every feasible
RDM and does not affect the minimizers. The lower bound of a relaxation $C$,
the minimum of $\ev{H(\lambda)}$ over the RDMs that satisfy its conditions,
is therefore
\begin{equation}
  \begin{aligned}
  E_C(\lambda)&=\min_C\ev{H(\lambda)}\\
  &=E_{\HF}(\lambda)+\min_C\ev{H_{\mathrm d}(\lambda)+\lambda W}\\
  &\equiv E_{\HF}(\lambda)+\widetilde E_C(\lambda),
  \end{aligned}
  \label{eq:ectilde}
\end{equation}
where $\widetilde E_C(\lambda)$, the bound measured from the Hartree--Fock
energy, is the correlation energy of the relaxation.
Second, $W=V_{2,2}+V_{3,1}+V_{1,3}$ satisfies the assumptions of the lemma: it
is Hermitian, conserves the number of electrons, has degree four, and
annihilates $|\HF\rangle$, because it contains only the types of
Table~\ref{tab:types} other than $V_{4,0}$ and $V_{0,4}$. Third, with $R=W$,
part (ii) of the lemma shows that $\min_C\ev{H_{\mathrm d}(\lambda)+\lambda W}$
and $\min_C\ev{H_{\mathrm d}(\lambda)}$ differ by $O(|\lambda|^3)$. Hence, the
second-order coefficients of the two bounds coincide, and through second order
it suffices to study $H_{\mathrm d}(\lambda)$; the tangent problem and the sum
rules of Secs.~\ref{sec:tp}--\ref{sec:t2} are formulated for
$H_{\mathrm d}(\lambda)$. The lemma also shows that, at the optimum, the
occupations are of second order and the coherences of first order. Hence,
$\widetilde E_C(\lambda)$ of Eq.~\eqref{eq:ectilde} is of second order for every
relaxation that contains PQG. Whether its second-order coefficient
$\lim_{\lambda\to0}\widetilde E_C(\lambda)/\lambda^2$ equals $E_2$ is a separate
question, which the lemma does not address; it is decided by the tangent
problem of Eq.~\eqref{eq:tangent} and the sum rules of
Secs.~\ref{sec:sumrulesec}--\ref{sec:t2p}.

The term $W$ can be neglected only through second order. At third order, it
contributes: for a physical state, it gives exactly
$\lambda^3E_3=\lambda^3\ev{\Psi_1|V_{2,2}|\Psi_1}$, the particle--particle,
hole--hole, and particle--hole terms of Eq.~\eqref{eq:e3}. The third-order
result, Corollary~\ref{cor:mp3}, therefore concerns the full $H(\lambda)$, with
$W$ retained.

\subsection{Second-order tangent problem}\label{sec:tp}
In this subsection, we reduce the second-order coefficient of the bound to a
finite-dimensional minimization over the occupations and the coherences. The
reduction rests on an \emph{assumption}, which we state at the outset: we
\emph{assume} that, along the optimal RDMs, the coherences
$\ev{\Adag{ij}{ab}}=2\Gamma^{ab}_{ij}$, the occupations $\ev{q_p}$, and the
pair occupations $\ev{q_pq_q}$ ($p\ne q$) have regular expansions in $\lambda$,
\begin{equation}
  \begin{gathered}
  \ev{\Adag{ij}{ab}}=\lambda c_{ij}^{ab}+O(\lambda^2),\qquad
  \ev{q_p}=\lambda^2\nu_p+O(\lambda^3),\\
  \ev{q_pq_q}=\lambda^2\nu_{pq}+O(\lambda^3),
  \end{gathered}
  \label{eq:expansion}
\end{equation}
as the exact ground state does. The orders in Eq.~\eqref{eq:expansion}, first
for the coherences and second for the occupations, follow from
Lemma~\ref{lem:reduction}; the regularity, that is, the existence of the
coefficients $c_{ij}^{ab}$, $\nu_p$, and $\nu_{pq}$, is assumed and is not proved here. The
tangent problem below and the criterion of Sec.~\ref{sec:criterion} depend on
this assumption. The theorems of Secs.~\ref{sec:pqg}--\ref{sec:t2p} do not:
their lower bounds are proved by certificates and their upper bounds by
explicit feasible RDMs or physical states (Sec.~\ref{sec:criterion}). The
tangent problem thus serves to identify the sum rules, to show that they are
necessary, and to guide the construction of the certificates; the theorems
then establish the corresponding bounds without the assumption.

The correlation energy $\widetilde E_C(\lambda)$ of the relaxation $C$ is
defined in Eq.~\eqref{eq:ectilde}. It is nonpositive, because the
Hartree--Fock RDM is feasible and gives zero, and it is $O(\lambda^2)$ by
Lemma~\ref{lem:reduction}, because the gain through the coherences is at most
of order $|\lambda|\eta^{1/2}$ with $\eta=O(\lambda^2)$. Hence, the zeroth- and
first-order coefficients of $E_C(\lambda)$ equal $E_0$ and $E_1$ for every
relaxation that contains PQG. By Lemma~\ref{lem:reduction}, it suffices to
minimize $\ev{H_{\mathrm d}(\lambda)}$ to determine the second-order
coefficient. The question is whether
$\widetilde E_C(\lambda)=\lambda^2E_2+o(\lambda^2)$; that the second-order
coefficient equals $E_2$ is not evident, because the relaxation minimizes over
RDMs that need not arise from an $N$-electron state.

At $\lambda=0$, $H(0)=F$, and because of the gap the Hartree--Fock RDM is the
unique minimizer of every relaxation that contains PQG
(Sec.~\suppref{s:sec:hfpoint}). As $\lambda\to0$, the optimal RDM therefore
tends to the Hartree--Fock RDM; for $\lambda>0$, it departs from it and need
not arise from any $N$-electron state. The second-order coefficient is thus
determined by how feasible RDMs leave the Hartree--Fock point.

The objective is Eq.~\eqref{eq:hdR} with $R=0$: the first term,
$\sum_pE_p\ev{q_p}$, is the cost of the occupations of the virtual orbitals and
the vacancies of the occupied orbitals, which are diagonal elements of the
1-RDM, and the second term is the energy gained through the coherences
$\ev{\Adag{ij}{ab}}=2\Gamma^{ab}_{ij}$ between the Hartree--Fock determinant and
$\Phi_{ij}^{ab}$. Both are functions of $\lambda$ through the RDM. The
coherence $\ev{\Adag{ij}{ab}}=\ev{a_a^\dagger a_b^\dagger a_ja_i}=2\Gamma^{ab}_{ij}$,
the element of the 2-RDM between the occupied pair $ij$ and the virtual pair
$ab$, vanishes at the Hartree--Fock point, and by Lemma~\ref{lem:reduction} it is of first order at the optimum;
we denote its first-order coefficient by $c_{ij}^{ab}$. The occupation
$\ev{q_p}$, a diagonal element of $\gamma$ or of $1-\gamma$, is of second order;
we denote its second-order coefficient by $\nu_p$. These are the expansions
assumed in Eq.~\eqref{eq:expansion}; written with the 2-RDM, the first reads
$2\Gamma^{ab}_{ij}=\lambda c_{ij}^{ab}+O(\lambda^2)$. For the exact state, $c_{ij}^{ab}=t_{ij}^{ab}$, so $c$ is the analog of the
first-order amplitudes for the relaxation. Consider a feasible curve
of RDMs that starts at the Hartree--Fock point and has the expansions of
Eq.~\eqref{eq:expansion}. Along it, the cost is
$\lambda^2\sum_pE_p\nu_p+O(\lambda^3)$ and the gain is
$\tfrac12\lambda\sum_{ijab}\ev{ab\|ij}(\lambda c_{ij}^{ab}+O(\lambda^2))$; the
factor $\lambda$ of the gain and the first order of the coherences combine
into the same power as the second order of the occupations, so that
\begin{equation}
  \ev{H_{\mathrm d}(\lambda)}
  =\lambda^2\Big[\sum_pE_p\nu_p+\tfrac12\sum_{ijab}\ev{ab\|ij}c_{ij}^{ab}\Big]
   +O(\lambda^3).
  \label{eq:alongcurve}
\end{equation}
The bracket depends only on the second-order data $(c,\nu)$ of the curve. On
the one hand, every feasible curve gives an upper bound on the minimum at each
$\lambda$, so the limit of $\widetilde E_C(\lambda)/\lambda^2$ does not exceed
the bracket of any feasible curve. On the other hand, the minimizers themselves
form a feasible curve with such expansions, which attains the limit. Hence,
\begin{equation}
  \lim_{\lambda\to0}\frac{\widetilde E_C(\lambda)}{\lambda^2}=
  \min\Big[\sum_p E_p \nu_p+\tfrac12\sum_{ijab}\ev{ab\|ij}c_{ij}^{ab}\Big],
  \label{eq:tangent}
\end{equation}
where the minimum is taken over the second-order data $(c,\nu,\dots)$ of
feasible curves through the Hartree--Fock point (the tangent set, whose
elements we call tangent points), not over
data that merely satisfy the positivity conditions expanded formally to second
order; we call this minimization the second-order tangent problem. As a check,
the exact state has $c=t$ and $\nu_p=w_p(t)$ (Sec.~\ref{sec:sumrulesec}). With
$\sum_pE_pw_p(t)=\tfrac14\sum_{ijab}|\varepsilon_{ij}^{ab}|(t_{ij}^{ab})^2$ and
$\ev{ab\|ij}=\varepsilon_{ij}^{ab}t_{ij}^{ab}$, the bracket becomes
$-\tfrac14\sum_{ijab}\varepsilon_{ij}^{ab}(t_{ij}^{ab})^2
+\tfrac12\sum_{ijab}\varepsilon_{ij}^{ab}(t_{ij}^{ab})^2
=\tfrac14\sum_{ijab}\ev{ab\|ij}^2/\varepsilon_{ij}^{ab}=E_2$. Without the
conditions, the coherences could be made arbitrarily large at no cost in the
occupations, and the bound would diverge; the positive semidefiniteness of the
RDM matrices couples the two (Sec.~\ref{sec:lemma}).

\subsection{One-orbital sum rule}\label{sec:sumrulesec}
The exact state shows how occupations and coherences must be related. In
intermediate normalization, it is
$\Psi=|\HF\rangle+\lambda\Psi_1+O(\lambda^2)$ with
$\Psi_1=\tfrac14\sum_{ijab}t_{ij}^{ab}\Phi_{ij}^{ab}$, in which each distinct
double excitation appears with coefficient $t_{ij}^{ab}$, and its norm is
$1+O(\lambda^2)$. For the coherence, $\Adag{ij}{ab}|\HF\rangle=\Phi_{ij}^{ab}$,
so $\ev{\Adag{ij}{ab}}=\lambda\langle\Psi_1|\Phi_{ij}^{ab}\rangle+O(\lambda^2)
=\lambda t_{ij}^{ab}+O(\lambda^2)$, that is, $c_{ij}^{ab}=t_{ij}^{ab}$. For the
occupation, $q_p|\HF\rangle=0$ and $\langle\HF|q_p=0$, so
$\ev{q_p}=\lambda^2\langle\Psi_1|q_p|\Psi_1\rangle+O(\lambda^3)$. A doubly excited
determinant is an eigenvector of $q_p$ with eigenvalue one if $p$ is one of
its four orbitals and zero otherwise, and distinct determinants are
orthonormal; hence, $\langle\Psi_1|q_p|\Psi_1\rangle$ is the sum of
$(t_{ij}^{ab})^2$ over the distinct double excitations that contain $p$. The
exact state therefore obeys
\begin{equation}
  \nu_p=w_p(t);
  \label{eq:sumrule}
\end{equation}
for example, $\nu_a=\tfrac12\sum_{ijb}(t_{ij}^{ab})^2$ for a virtual orbital and
$\nu_i=\tfrac12\sum_{jab}(t_{ij}^{ab})^2$ for an occupied orbital. These are the diagonal elements of the unrelaxed MP2
one-particle density matrix: the probability that orbital $p$ is excited is the
total weight of the double excitations that contain it. Equation~\eqref{eq:sumrule}
is the target; the question is which relaxations enforce it as an inequality,
$\nu_p\ge w_p(c)$.

\subsection{Positivity at second order}\label{sec:lemma}
Positive semidefiniteness turns into inequalities between second-order and
first-order quantities. The mechanism is visible in a $2\times2$ example. Let
$X$ be an operator that annihilates $|\HF\rangle$ and $R$ an operator with
$\ev{\HF|R^\dagger R|\HF}=1$. Near the Hartree--Fock point, their Gram matrix
of expectation values has the form
\begin{equation}
  \begin{pmatrix}\ev{X^\dagger X}&\ev{X^\dagger R}\\
  \ev{R^\dagger X}&\ev{R^\dagger R}\end{pmatrix}
  =\begin{pmatrix}\lambda^2\nu_X&\lambda g\\ \lambda g&1\end{pmatrix}
   +\text{higher orders},
  \label{eq:twobytwo}
\end{equation}
because $\ev{X^\dagger X}$ vanishes at the Hartree--Fock point and the coupling
$\ev{X^\dagger R}$ is of first order. A nonnegative determinant requires
$\lambda^2\nu_X-\lambda^2g^2\ge0$, that is, $\nu_X\ge g^2$: the second-order
weight of $X$ is bounded from below by the square of its first-order coupling.
The following lemma generalizes this to several couplings and to a general
positive semidefinite matrix in place of the entry one. It is the matrix analog
of second-order perturbation theory: a zero eigenvalue of a positive
semidefinite matrix plays the role of a ground-state energy, a perturbation
shifts it at second order by a diagonal term minus the squared couplings to
the other eigenvectors divided by their eigenvalues, and positive
semidefiniteness requires this shift to be nonnegative
(Sec.~\suppref{app:lemma}). Hastings derived a perturbative form of this
condition, by Brillouin--Wigner perturbation theory, for a matrix of
expectation values whose unperturbed part is a projector (Sec.~III~A~2
of Ref.~\citenum{Hastings2023}); the lemma states its second-order part for a
general $M_0\succeq0$ with a direct proof.

\begin{lemma}\label{lem:schur}
Let $M(\lambda)=M_0+\lambda M_1+\lambda^2M_2+O(\lambda^3)$, with real
$\lambda$, be real symmetric or, more generally, Hermitian, with
$M_0\succeq0$ and $P_0M_1P_0=0$, where $P_0$ is the projector onto
$\ker M_0$. If $M(\lambda)\succeq0$ for small $\lambda>0$, then
$P_0(M_2-M_1M_0^{+}M_1)P_0\succeq0$.
\end{lemma}
Here $M_0^+$ is the Moore--Penrose pseudoinverse: if
$M_0=\sum_k\theta_ku_ku_k^{\mathsf T}$ with eigenvalues $\theta_k>0$ and orthonormal
eigenvectors $u_k$, then $M_0^+=\sum_k\theta_k^{-1}u_ku_k^{\mathsf T}$.
\begin{proof}[Proof sketch]
Test $M(\lambda)$ on the vector $x+\lambda z$ with $x\in\ker M_0$. The terms of
zeroth and first order in $\lambda$ vanish, so the $\lambda^2$ term must be
nonnegative for every $z$; minimizing it over $z$ gives
$x^\dagger(M_2-M_1M_0^{+}M_1)x\ge0$ (Sec.~\suppref{s:sec:schur}).
\end{proof}

We apply the lemma along a curve of feasible $(\gamma,\Gamma)$ through the
Hartree--Fock point, for example the optimal $(\gamma,\Gamma)$ at each
$\lambda$, with expectation values taken for these $(\gamma,\Gamma)$. Consider
the Gram matrix, with entries $\ev{O^\dagger O'}$, of an operator $X$ that
annihilates $|\HF\rangle$ and of operators $R_1,R_2,\dots$ that are
orthonormal at $|\HF\rangle$, $\ev{\HF|R_k^\dagger R_l|\HF}=\delta_{kl}$. At the Hartree--Fock point,
$M_0=\mathrm{diag}(0,1,1,\dots)$, because $X|\HF\rangle=0$. For small
$\lambda$, the couplings are of first order,
$\ev{X^\dagger R_k}=\lambda g_k+O(\lambda^2)$, and the Gram value of $X$, its
diagonal Gram element $\ev{X^\dagger X}$, is of second order, $\ev{X^\dagger X}=\lambda^2\nu_X+O(\lambda^3)$, because
$X^\dagger X$ creates and annihilates equal numbers of quasiparticles; this also
gives $P_0M_1P_0=0$. The lemma then yields
\begin{equation}
  \nu_X\ge\sum_kg_k^2 :
  \label{eq:nuX}
\end{equation}
an operator that annihilates the Hartree--Fock state must acquire, at second
order, at least the sum of the squares of its first-order couplings to the
excitations created from that state. In terms of RDM elements, for
$X=a_ba_a$ and $R=a_ja_i$, with $a,b$ virtual and $i,j$ occupied, the Gram
matrix is the principal submatrix
$\left(\begin{smallmatrix}2\Gamma^{ab}_{ab}&2\Gamma^{ab}_{ij}\\
2\Gamma^{ij}_{ab}&2\Gamma^{ij}_{ij}\end{smallmatrix}\right)$ of $P$, equal to
$\mathrm{diag}(0,1)$ at the Hartree--Fock point; the coupling is the coherence
$2\Gamma^{ab}_{ij}=\lambda c_{ij}^{ab}$, and Eq.~\eqref{eq:nuX} reads
$\liminf_{\lambda\to0}\lambda^{-2}[\Gamma^{ab}_{ab}-\sum_{ij}(\Gamma^{ab}_{ij})^2]\ge0$,
that is, $\nu_{ab}\ge w_{ab}(c)$. Here
$\nu_{ab}$ is the pair occupation, the second-order coefficient of
$\ev{q_aq_b}=\ev{n_an_b}=2\Gamma^{ab}_{ab}$, and $w_{ab}(c)$ is the weight of
Eq.~\eqref{eq:weight} for the double excitations that contain both $a$ and
$b$; pair occupations $\nu_{pq}$ for general orbitals are defined in
Sec.~\ref{sec:pqg}.

Which inequalities a relaxation implies depends on which operators $X$ and
$R_k$ appear together in one of its matrices. The sum rule of
Eq.~\eqref{eq:sumrule} is Eq.~\eqref{eq:nuX} for a single quasiparticle
annihilator, $X=\psi_p$, with $R_k$ the products of the quasiparticle creators
of the other three orbitals of the double excitations that contain $p$ and
$g_k=\pm c_{ij}^{ab}$. These $R_k$ are products of three creation or
annihilation operators, whereas $X=\psi_p$ is a single one, so the sum rule
requires a matrix that contains both one-index and three-index operators. The matrices of PQG contain only pair annihilators,
$X=\psi_q\psi_p$, and yield the weaker pair rule of Sec.~\ref{sec:pqg}; $T_2'$, in its particle and hole forms,
contains $\psi_p$ and enforces the sum rule itself (Sec.~\ref{sec:t2p}).

\subsection{Criterion}\label{sec:criterion}
We now determine exactly where a relaxation can gain energy below MP2. Completing
the square in the objective of Eq.~\eqref{eq:tangent} for each double
excitation separates it into the MP2 energy, a cost for coherences that
differ from the exact amplitudes, and a balance between occupations and
coherences. Only the last term can be negative, and it is nonnegative exactly when the occupations compensate for the coherences, which is what the sum rule
expresses.

\begin{proposition}[sufficient condition]\label{prop:criterion}
If every feasible point of the tangent problem satisfies the energy-weighted
inequality $\sum_pE_p\nu_p\ge\tfrac14\sum_{ijab}|\varepsilon_{ij}^{ab}|(c_{ij}^{ab})^2$, the
$\lambda^2$ coefficient of the relaxation equals $E_2$. In particular, it
suffices that $\nu_p\ge w_p(c)$ for every $p$.
\end{proposition}
\begin{proof}
Completing the square for each double excitation and using
$\sum_pE_pw_p(c)=\tfrac14\sum_{ijab}|\varepsilon_{ij}^{ab}|(c_{ij}^{ab})^2$ gives the
identity
\begin{equation}
  \begin{aligned}
  &\sum_pE_p\nu_p+\tfrac12\sum_{ijab}\ev{ab\|ij}c_{ij}^{ab}\\
  &\quad=E_2+\tfrac14\sum_{ijab}|\varepsilon_{ij}^{ab}|\big(c_{ij}^{ab}-t_{ij}^{ab}\big)^2\\
  &\qquad+\sum_pE_p\big(\nu_p-w_p(c)\big).
  \end{aligned}
  \label{eq:decomposition}
\end{equation}
The second term is nonnegative, and the third is nonnegative under either
hypothesis.
\end{proof}
The second term of Eq.~\eqref{eq:decomposition} is the cost of coherences that
differ from the exact amplitudes, and the third measures whether the occupations compensate for the coherences. A relaxation can fall below $E_2$ only by
allowing the third term to be negative.

The conditions of a relaxation do not involve the Hamiltonian, so its tangent
set, the set of second-order data $(c,\nu,\dots)$ of feasible curves through
the Hartree--Fock point, depends only on the orbitals and the set of double
excitations. The sum rule is also necessary in a sense made precise below.
Because the conditions do not
depend on the Hamiltonian, we may choose the Hamiltonian to probe a given
tangent point: choosing couplings for which the exact amplitudes equal its
coherences removes the second term of Eq.~\eqref{eq:decomposition}, and a
large energy for an orbital that violates the rule then lowers the coefficient below $E_2$. The following proposition states
this precisely.

\begin{proposition}[equivalence]\label{prop:equiv}
Fix a set of double excitations and a relaxation. Within the tangent problem, the
$\lambda^2$ coefficient equals $E_2$ for all $E_p>0$ and all real
$\ev{ab\|ij}$ if and only if every tangent point satisfies
$\nu_p\ge w_p(c)$ for all $p$. For fixed $E_p$, the
$\lambda^2$ coefficient equals $E_2$ for all $\ev{ab\|ij}$ if and only if every
tangent point satisfies $\sum_pE_p\nu_p\ge\tfrac14\sum_{ijab}|\varepsilon_{ij}^{ab}|(c_{ij}^{ab})^2$.
\end{proposition}
\begin{proof}[Proof sketch]
Sufficiency is Proposition~\ref{prop:criterion}. For necessity, choose
$\ev{ab\|ij}=\varepsilon_{ij}^{ab}c_{ij}^{ab}$ so that $t_{ij}^{ab}=c_{ij}^{ab}$; the objective
minus $E_2$ is then $\sum_pE_p(\nu_p-w_p(c))$, which a large $E_p$ makes
negative if $\nu_p<w_p(c)$ (Sec.~\suppref{s:sec:equiv}).
\end{proof}
Because every set of positive $E_p$ can be realized by orbital energies with
$\mu$ in the gap, Proposition~\ref{prop:equiv} applies to model Hamiltonians of
the reduced form with arbitrary energies and couplings. For a particular
molecule, only the energy-weighted inequality is required, and a relaxation may
reproduce MP2 without enforcing the sum rule; Hastings's model with an
uncoupled orbital of high energy (Sec.~\ref{sec:fail}) is an example for PQG
(Sec.~\suppref{s:sec:hastings}).

Propositions~\ref{prop:criterion} and \ref{prop:equiv} are statements about
the tangent problem: they assume that the optimum has a regular expansion and
that tangent points lift to feasible curves. The
theorems below do not rely on these assumptions: lower bounds are proved by
certificates and upper bounds by explicit feasible RDMs or physical states.

\section{The \texorpdfstring{$P$, $Q$, $G$}{P, Q, G} conditions}\label{sec:pqg}

We first determine how much of the sum rule the two-particle conditions can enforce.
Their matrices contain operators of two creation or annihilation operators,
so the quasiparticle operator that annihilates $|\HF\rangle$ in
Lemma~\ref{lem:schur} can only be a pair $\psi_q\psi_p$, never a single
$\psi_p$. The $P$, $Q$, and $G$ conditions therefore constrain the occupations
through pair occupations. For $p\neq q$, the pair occupation $\ev{q_pq_q}$ is a linear
function of $\gamma$ and $\Gamma$; for example, $\ev{q_aq_b}=2\Gamma^{ab}_{ab}$
for virtual orbitals and $\ev{q_aq_i}=\gamma^a_a-2\Gamma^{ai}_{ai}$ for a
virtual and an occupied orbital. The diagonal elements of $P$, $Q$, and $G$
give $\ev{q_pq_q}=\ev{(\psi_q\psi_p)^\dagger\psi_q\psi_p}\ge0$ and
$\ev{q_p(1-q_q)}=\ev{(\psi_q^\dagger\psi_p)^\dagger\psi_q^\dagger\psi_p}\ge0$,
so that $0\le\ev{q_pq_q}\le\ev{q_p}$. Hence, $\ev{q_pq_q}$ is also of second
order, and its coefficient $\nu_{pq}$ in Eq.~\eqref{eq:expansion} satisfies
$0\le\nu_{pq}\le\nu_p$. The pair occupations do not enter the second-order objective of
Eq.~\eqref{eq:tangent}. For the exact state,
$\nu_{pq}=w_{pq}(t)$, the total weight of the double
excitations that contain both $p$ and $q$.

The following proposition is the pair version of the sum rule: the probability
that orbitals $p$ and $q$ are excited together must account for the coherences of all double excitations that contain both. It follows from Lemma~\ref{lem:schur}
with the pair annihilator $\psi_q\psi_p$ in the kernel and the pair creators of
the other two orbitals in the range.

\begin{proposition}[pair sum rule]\label{prop:pair}
Every feasible point of the PQG tangent problem satisfies, for all $p\neq q$,
\begin{equation}
  \nu_{pq}\ge w_{pq}(c),\qquad \nu_p\ge \nu_{pq}.
\end{equation}
\end{proposition}
\begin{proof}
The quasiparticle pair annihilator $X=\psi_q\psi_p$ annihilates $|\HF\rangle$.
In terms of electron operators, it is an element of $P$ (two virtual orbitals),
$Q$ (two occupied orbitals), or $G$ (one of each). For every double excitation
$ij\to ab$ that contains $p$ and $q$, let $R_{ij}^{ab}=\psi_s^\dagger\psi_r^\dagger$,
where $r$ and $s$ are its other two orbitals. Because $X^\dagger R_{ij}^{ab}$ is
proportional to $\Adag{ij}{ab}$, which conserves the number of electrons,
$R_{ij}^{ab}$ belongs to the same space as $X$. These operators are orthonormal
at $|\HF\rangle$, and $\ev{X^\dagger R_{ij}^{ab}}=\pm\lambda c_{ij}^{ab}$.
Lemma~\ref{lem:schur} gives
$\nu_{pq}=\lim_{\lambda\to0}\lambda^{-2}\ev{X^\dagger X}\ge w_{pq}(c)$. The second inequality is
the Gram value of $\psi_q^\dagger\psi_p$,
$\ev{q_p(1-q_q)}\ge0$.
\end{proof}

The pair rule suffices in the following case. If every double excitation that contains $p$
also contains one fixed orbital $q(p)$, the pair weight $w_{p,q(p)}$ equals the
one-orbital weight $w_p$, and $\nu_p\ge\nu_{p,q(p)}$ closes the gap. We call
$q(p)$ a partner of $p$. An example is H$_2$ in a minimal basis, whose only
double excitation $1\sigma_g\alpha1\sigma_g\beta\to1\sigma_u\alpha1\sigma_u\beta$
gives every orbital a partner. The theorem below turns this argument into a
certificate: each orbital $p$ receives the square of its pair operator with
$q(p)$, corrected at first order by the double excitations.

\begin{theorem}[partner condition]\label{thm:partner}
Suppose that every orbital $p$ that belongs to a double excitation with
$\ev{ab\|ij}\ne0$ has a partner $q(p)\ne p$
that is contained in every double excitation with $\ev{ab\|ij}\ne0$ that
contains $p$. Then the $\lambda^2$
coefficient of the PQG bound equals $E_2$.
\end{theorem}
\begin{proof}
Only the double excitations with $\ev{ab\|ij}\ne0$ enter the objective, so
we restrict the weights $w_p$ and $w_{pq}$ and the sums of
Proposition~\ref{prop:criterion} to these excitations. In the tangent problem,
$\nu_p\ge \nu_{p,q(p)}\ge w_{p,q(p)}(c)=w_p(c)$ with the restricted weights,
and Proposition~\ref{prop:criterion} applies. A certificate is constructed as
follows; the sums over $p$ run over the orbitals that belong to a double
excitation with $\ev{ab\|ij}\ne0$, and every other orbital contributes
$E_pq_p=E_p\psi_p^\dagger\psi_p$, a diagonal element of $D_1$ or $Q_1$. Let $X_p=\psi_{q(p)}\psi_p$, let $R_{ij;p}^{ab}$ be the pair creator of
the other two orbitals of $ij\to ab$, as in the proof of
Proposition~\ref{prop:pair}, and choose signs $\sigma_{ij;p}^{ab}=\pm1$ such
that $X_p^\dagger\sigma_{ij;p}^{ab}R_{ij;p}^{ab}=\Adag{ij}{ab}$. With
\begin{equation}
  O_p=\sqrt{E_p}\Big(X_p-\lambda\sum_{(ij,ab)\ni p}t_{ij}^{ab}\sigma_{ij;p}^{ab}R_{ij;p}^{ab}\Big),
\end{equation}
$\sum_pO_p^\dagger O_p$ contains $\sum_pE_pq_pq_{q(p)}$ at zeroth order and
$-\tfrac14\lambda\sum_{ijab}t_{ij}^{ab}(E_i+E_j+E_a+E_b)(\Adag{ij}{ab}+\Aop{ij}{ab})
=\tfrac14\lambda\sum_{ijab}\ev{ab\|ij}(\Adag{ij}{ab}+\Aop{ij}{ab})$ at first order. The
zeroth-order remainder $\sum_pE_pq_p(1-q_{q(p)})$ is a sum of $P$, $Q$, and $G$
squares. At second order, $\sum_pO_p^\dagger O_p$ contains
$\lambda^2\sum_pE_pT_p^\dagger T_p$ with
$T_p=-\sum_{(ij,ab)\ni p}t_{ij}^{ab}\sigma_{ij;p}^{ab}R_{ij;p}^{ab}$, and
$\sum_pE_p\ev{\HF|T_p^\dagger T_p|\HF}=\sum_pE_pw_p(t)
=\tfrac14\sum_{ijab}|\varepsilon_{ij}^{ab}|(t_{ij}^{ab})^2=-E_2$,
and the
remainder annihilates $|\HF\rangle$. By Lemma~\ref{lem:reduction}(i), and
because $\eta=O(\lambda^2)$ at the minimizer of $\ev{H_{\mathrm d}(\lambda)}$
(Lemma~\ref{lem:reduction}(ii) with $R=0$), the remainder changes the bound
only at $O(\lambda^4)$ (Sec.~\ref{sec:reduction}). Hence,
$\widetilde E_{\mathrm{PQG}}\ge\lambda^2E_2+O(\lambda^3)$ by
Lemma~\ref{lem:reduction}(ii); the opposite inequality holds because every physical
state is feasible.
\end{proof}

\begin{corollary}\label{cor:partner}
If the PQG coefficient differs from $E_2$, then some orbital has no partner.
\end{corollary}
The converse does not hold: Hastings's model contains an orbital without a
partner, yet its PQG coefficient equals $E_2$ when its uncoupled orbital
(Sec.~\ref{sec:fail}) lies high enough in energy (Proposition~\suppref{prop:hastings}). In addition, \numTriplesWithUnpartnered{} of
the \numTriplesCount{} H$_4$ subsets of three double excitations studied in
Sec.~\suppref{s:sec:secondorder} contain an orbital without a partner, yet none of these
subsets shows a deficit, that is, a PQG second-order coefficient below $E_2$
(Sec.~\ref{sec:fail}), at the numerical resolution. The reassignment of the
chemical potential discussed in Sec.~\suppref{s:sec:hastingspqg}, in which
$\mu$ is chosen to distribute the cost of the shared orbital between the two
double excitations, is one mechanism by which
the partner condition of Theorem~\ref{thm:partner} fails to be necessary.

\section{Failure of the \texorpdfstring{$P$, $Q$, $G$}{P, Q, G} conditions}\label{sec:fail}

Without partners, the pair rule can be too weak. Hastings gave the smallest
example:\cite{Hastings2022} in his model of eight spin orbitals (modes), two double excitations
share only one orbital, which therefore has no partner. The remaining
spin orbital, the uncoupled orbital, takes part in no double excitation; its
energy is denoted by $e_4$ (Sec.~\suppref{s:sec:hastings}). The
PQG bound misses the second-order energy even at a fixed number of electrons
(Sec.~II~A~2 of Ref.~\citenum{Hastings2022}). The mechanism is a configuration
that carries both double excitations at once, with the shared orbital excited
only once; the PQG conditions allow the coherences with the Hartree--Fock
determinant to be compensated by this configuration of lower
excitation energy. For this model, we
determine the PQG coefficient exactly, find that it depends on the energy $e_4$
of the uncoupled orbital, and show that $T_2$ restores the
second-order coefficient (Sec.~\suppref{s:sec:hastings}).

A deficit of the same kind occurs in a real molecule, linear H$_4$
(Sec.~\suppref{s:sec:secondorder}). We measure it by the second-order ratio
$r(\lambda)=1+[E(\lambda)-E_C(\lambda)]/(\lambda^2|E_2|)$, which tends to the
ratio of the $\lambda^2$ coefficient of $E_C$ to $E_2$ as $\lambda\to0$, and
by its extrapolation $r_0$ to $\lambda=0$ (Sec.~\suppref{s:sec:extrapolation});
$r_0=1$ means that the relaxation reproduces MP2.
The deficit persists in the doubles-only Hamiltonian of Eq.~\eqref{eq:hd}
restricted to the \numHfourDoublesCount{} distinct double excitations with
$\ev{ab\|ij}\ne0$, and it arises only collectively: none of the
\numTriplesCount{} subsets of three excitations shows a deficit within the
resolution, whereas \numQuadsAbove{} of the \numQuadsCount{} subsets of four
do, where a deficit means $r_0>\numDeficitThreshold$. The largest deficit occurs for \numClusterList. In this cluster of four
double excitations, the
\numClusterUnpartneredCount{} orbitals \numClusterUnpartnered{} have no
partner. As in Hastings's model, the deficit requires several excitations that
are linked through orbitals without a partner. We have not constructed an
explicit RDM for this case.

\section{The \texorpdfstring{$T_2'$}{T2'} condition}\label{sec:t2p}

The one-orbital sum rule needs a matrix that contains the single quasiparticle
annihilator $\psi_p$ together with the cubic operators that create the other
three quasiparticles of each double excitation (Sec.~\ref{sec:lemma}). The
$T_2'$ condition of Braams, Percus, and Zhao provides such matrices: it
borders the $T_2$ matrix of cubic operators with one-index operators. Its
particle form, Eq.~\eqref{eq:t2p}, contains $\psi_a=a_a$ for a virtual
orbital $a$, the corresponding hole form contains $\psi_i=a_i^\dagger$ for an
occupied orbital $i$, and the two forms are equivalent at fixed $N$
(Proposition~\ref{prop:ph}). We
therefore expect $T_2'$ to enforce the sum rule, and Theorem~\ref{thm:t2p}
confirms this with a certificate that contains one square for each orbital.

\begin{theorem}\label{thm:t2p}
For a canonical RHF reference with $\varepsilon_a>\varepsilon_i$, the
$\lambda^2$ coefficient of the PQG$+T_2'$ bound equals $E_2$. It suffices to
impose $T_2'$ either in the particle form of Eq.~\eqref{eq:t2p} or in the
corresponding hole form (Proposition~\ref{prop:ph}).
\end{theorem}
The certificate is built from the exact first-order wave function. For each
double excitation $ij\to ab$ that contains $p$, let $\tau_{ij;p}^{ab}$ be the
product of the quasiparticle creators of its other three orbitals, with a sign
$\sigma_{ij;p}^{ab}$ such that
$\psi_p^\dagger\sigma_{ij;p}^{ab}\tau_{ij;p}^{ab}=\Adag{ij}{ab}$, and let
$\tau_p=-\sum_{(ij,ab)\ni p}t_{ij}^{ab}\sigma_{ij;p}^{ab}\tau_{ij;p}^{ab}$. The
operator $\psi_p+\lambda\tau_p$ then annihilates the first-order wave function
through first order: removing a quasiparticle from $p$ and adding the other
three of each excitation cancel. The certificate is
\begin{equation}
  \sum_pE_p\Big[(\psi_p+\lambda\tau_p)^\dagger(\psi_p+\lambda\tau_p)+\lambda^2\tau_p\tau_p^\dagger\Big]
  \label{eq:t2pcert}
\end{equation}
\begin{proof}[Proof sketch]
At fixed $N$, Eq.~\eqref{eq:t2pcert} equals
$H_{\mathrm d}(\lambda)+\lambda^2\sum_pE_p\{\tau_p,\tau_p^\dagger\}$: its zeroth-
and first-order terms reproduce $H_{\mathrm d}(\lambda)$. The Hartree--Fock
value of the second-order term is $-E_2$, and the rest annihilates
$|\HF\rangle$ and changes the bound only at $O(\lambda^4)$ by
Lemma~\ref{lem:reduction}. For a virtual orbital, each bracket is the particle
form of $T_2'$; for an occupied orbital, it is the hole form. The details are
in Sec.~\suppref{s:sec:t2p}.
\end{proof}

In terms of RDM elements, the particle form of $T_2'$ contains, for a virtual
orbital $a$, the corner element $\gamma^a_a$ of the 1-RDM and, in its border,
the elements $\ev{(a_b^\dagger a_ja_i)^\dagger a_a}=2\Gamma^{ij}_{ab}$ that
couple $a_a$ to the cubic operators $a_b^\dagger a_ja_i$, whose diagonal $T_2$
elements equal one at the Hartree--Fock point. Lemma~\ref{lem:schur} then gives
\begin{equation}
  \liminf_{\lambda\to0}\lambda^{-2}\Big[\gamma^a_a-2\sum_{ijb}\big(\Gamma^{ab}_{ij}\big)^2\Big]\ge0,
\end{equation}
that is, $\nu_a\ge w_a(c)$, which is the one-orbital sum rule for the virtual
orbital $a$; the hole form
gives the analogous bound for the vacancy $1-\gamma^i_i$ of an occupied
orbital. In PQG, the elements coupled to $\Gamma^{ab}_{ij}$ are pair
occupations, such as $2\Gamma^{ab}_{ab}$ and $\gamma^a_a-2\Gamma^{ai}_{ai}$,
rather than $\gamma^a_a$ itself; this is why PQG enforces only the pair sum
rule.

The certificate of Eq.~\eqref{eq:t2pcert} is Hastings's fragment of the
three-particle positivity conditions (Sec.~II~B of Ref.~\citenum{Hastings2022})
formulated for the fixed-$N$ 2-RDM, and Theorem~\ref{thm:t2p} identifies its
terms with elements of $T_2'$. Its occupied-orbital terms are hole forms, and
more general certificates contain squares whose two linear parts differ. The
following identity shows that, at fixed $N$, all of them reduce to the
particle form of $T_2'$. The equivalence is known;\cite{BraamsPercusZhao2007}
what we add is the explicit identity, which converts such certificates term by
term. We write $\mathcal T(A;B,C)=(A+B)^\dagger(A+B)+(A+C)(A+C)^\dagger$; the hole form
is $\mathcal Q(A,L)=\mathcal T(A;0,L)$, with $L$ in the span of $a_s$.

\begin{proposition}[particle--hole equivalence; known result\cite{BraamsPercusZhao2007}]\label{prop:ph}
Let $A$ be in the span of $a_p^\dagger a_qa_r$ and $B$ and $C$ in the span of
$a_s$, and let $\mathcal D(A,L)=(A+L)^\dagger(A+L)+AA^\dagger$. For $N\ge1$,
$A'=A+\Nop C/N$, and $L'=B-(N-1)C/N$,
\begin{equation}
  \begin{aligned}
  &\mathcal D(A',L')-\mathcal T(A;B,C)\\
  &\quad=(\Nop-N)\Big[\frac{K_C-2R_C+C^\dagger B+B^\dagger C}{N}+\frac{s(\Nop+N)}{N^2}\Big],
  \end{aligned}
\end{equation}
with $R_C=C^\dagger C$, $\{C,C^\dagger\}=s\cdot1$ for a number $s$, and
$K_C=\{A^\dagger,C\}+\{C^\dagger,A\}$.
\end{proposition}
\begin{proof}[Proof sketch]
Because $A$ and $C$ lower the number of electrons by one, $\Nop$ can be moved
through them at the cost of a shift by one; expanding both sides then leaves
only terms proportional to $\Nop-N$ (Sec.~\suppref{s:sec:ph}).
\end{proof}
The right-hand side has zero expectation value under the fixed-$N$ conditions,
because the operators in the bracket conserve the number of electrons and have
degree at most two. Hence, $\ev{\mathcal T(A;B,C)}=\ev{\mathcal D(A',L')}\ge0$ under PQG$+T_2'$.
Conversely, for $N>1$ the substitution can be inverted: with $B=0$,
$C=-NL''/(N-1)$, and $A=A''+\Nop L''/(N-1)$, the proposition gives
$\ev{\mathcal D(A'',L'')}=\ev{\mathcal Q(A,C)}$ for all $A''$ and $L''$. Hence, the particle
and hole forms of $T_2'$ are equivalent at fixed $N>1$, and either form may be
imposed in Theorem~\ref{thm:t2p}.
The operator $\Nop C$ contains monomials with repeated indices, so the full
index range of $T_2'$ is needed. We verified the identity in exact rational
arithmetic (\texttt{scripts/test\_certificates.py}). The generalized $\bar T_2$
condition of Mazziotti (Eq.~(37) of Ref.~\citenum{Mazziotti2006}) has, for
real coefficients, the form $\mathcal T(A;B,C)$; it is therefore equivalent to $T_2'$
at fixed $N\ge2$, and Theorem~\ref{thm:t2p} also applies to it.

Proposition~\ref{prop:ph} also places Hastings's third-order construction in
$T_2'$, which raises the accuracy from MP2 to MP3. For a Hamiltonian that
conserves the number of electrons, Sec.~III of Ref.~\citenum{Hastings2024}
writes the certificate as a sum, with positive weights, of terms
$(\phi+\tau)^\dagger(\phi+\tau)+\tau\tau^\dagger$ for the eigenoperators $\phi$
of a one-particle Hamiltonian with positive eigenvalues and
$(\phi+\tau)(\phi+\tau)^\dagger+\tau^\dagger\tau$ for those with negative
eigenvalues, where $\phi$ is a linear combination of annihilators and
$\tau=A+\ell$ consists of a part $A$ in the span of $a_p^\dagger a_qa_r$ and a
part $\ell$ in the span of $a_s$. These terms are $\mathcal T(A;\phi+\ell,\ell)$ and
$\mathcal T(A;\ell,\phi+\ell)$, respectively. Each square is built from an operator that
annihilates the exact ground state through first order, so the lower bound is
accurate through third order by the SoS analog of Wigner's $2n+1$ rule
(Sec.~II of Ref.~\citenum{Hastings2024}).

\begin{corollary}\label{cor:mp3}
For a canonical RHF reference with $\varepsilon_a>\varepsilon_i$ in a finite
basis, the PQG$+T_2'$ bound for Eq.~\eqref{eq:partition} is
$E_{\HF}(\lambda)+\lambda^2E_2+\lambda^3E_3+O(\lambda^4)$, where $E_3$ is the
third-order M{\o}ller--Plesset energy.
\end{corollary}
\begin{proof}[Proof sketch]
Hastings's construction, applied to $H(\lambda)-\mu(\Nop-N)$ with $\mu$ in the
gap, gives a lower bound $E_{\mathrm{SoS}}(\lambda)=E(\lambda)+O(\lambda^4)$
built from terms $\mathcal T(A;B,C)$. By Proposition~\ref{prop:ph}, these terms are
nonnegative under PQG$+T_2'$, so that
$E_{\mathrm{SoS}}(\lambda)\le E_{\mathrm{PQG}+T_2'}(\lambda)\le E(\lambda)$. A
finite number of steps of the construction suffices
(Sec.~\suppref{s:sec:mp3}).
\end{proof}

The proof of Theorem~\ref{thm:t2p} uses the linear element $\psi_p$ in the
kernel. Proposition~\ref{prop:ph} does not apply to sub-blocks restricted to
distinct indices or to fragments that contain only a few $\tau$ operators.

Nakata and Yasuda found that the PQG energy of noninteracting copies of a
molecule is not proportional to the number of copies.\cite{NakataYasuda2009}
For weak correlation, the question is whether the second-order error per
copy grows with the number of copies. Because the certificate of
Theorem~\ref{thm:t2p} is a sum of terms that belong to individual orbitals and
double excitations, it can be applied to each copy separately, which gives a
bound that is uniform in the number of copies.

\begin{proposition}\label{prop:extensive}
Let $H^{(M)}(\lambda)$ be the sum of $M$ identical, noninteracting copies of
the full Hamiltonian of Eq.~\eqref{eq:partition} for a closed-shell molecule
with $\varepsilon_a>\varepsilon_i$, with $MN$ electrons in total, and let
$\widetilde E^{(M)}_C(\lambda)=E^{(M)}_C(\lambda)-ME_{\HF}(\lambda)$. Then,
with the global $T_2'$ condition imposed on the full index range, including
repeated indices and indices of different copies,
$\widetilde E^{(M)}_{\mathrm{PQG}+T_2'}(\lambda)\ge M\big[\lambda^2E_2-C_3|\lambda|^3\big]$
for every $M\ge1$ and $|\lambda|\le\lambda_0$, where $E_2$ is the
second-order energy of one copy and $C_3$ and $\lambda_0$ depend only on one
copy. The same holds for PQG if the molecule
satisfies the partner condition of Theorem~\ref{thm:partner}.
\end{proposition}
\begin{proof}[Proof sketch]
The certificates of the copies add. Only the number of electrons of the whole
system is fixed, so the hole-form terms are converted with the total number
operator in Proposition~\ref{prop:ph}, which produces operators that involve
several copies; they belong to the global $T_2'$ space. The remainders of each
copy $f$ are controlled by the quasiparticle number $\eta_f$ of that copy, and
the Cauchy--Schwarz inequality bounds the total quasiparticle number at the
optimum by a constant times $M\lambda^2$ (Sec.~\suppref{s:sec:extensive}).
\end{proof}
Because every product of physical states of the copies is feasible, the bound
$E^{(M)}_{\mathrm{PQG}+T_2'}(\lambda)$ is at most $ME(\lambda)$. The
second-order coefficient of the PQG$+T_2'$ bound is therefore additive, and
any deviation of the energy per copy from extensivity is of order
$|\lambda|^3$ uniformly in $M$. With
$\widetilde E^{(M)}=\widetilde E^{(M)}_{\mathrm{PQG}+T_2'}$,
\begin{equation}
  \lim_{\lambda\to0}\sup_{M\ge1}\Big|\frac{\widetilde E^{(M)}(\lambda)}{M\lambda^2}-E_2\Big|=0,
\end{equation}
so that, whenever the replication limit $\lim_{M\to\infty}\widetilde E^{(M)}(\lambda)/M$
exists, taking it before $\lambda\to0$ gives the same second-order
coefficient.

For PQG$+T_2'$, Corollary~\ref{cor:mp3} yields a stronger statement.

\begin{corollary}\label{cor:uniform}
Under the assumptions of Proposition~\ref{prop:extensive}, there are constants
$C_4$ and $\lambda_1>0$, depending only on one copy, such that
\begin{equation}
  0\le E(\lambda)-\frac{E^{(M)}_{\mathrm{PQG}+T_2'}(\lambda)}{M}\le C_4\lambda^4
\end{equation}
for every $M\ge1$ and $|\lambda|\le\lambda_1$, where $E(\lambda)$ is the
exact energy of one copy.
\end{corollary}
\begin{proof}[Proof sketch]
Sum the third-order certificate of Corollary~\ref{cor:mp3} over the copies;
its remainder is local to each copy and bounded by a constant independent of
$M$ (Sec.~\suppref{s:sec:uniform}).
\end{proof}
Proposition~\ref{prop:extensive} does not rely on the construction of
Ref.~\citenum{Hastings2024}, and its statement for PQG under the partner
condition does not follow from Corollary~\ref{cor:uniform}. Neither result
shows that
$E^{(M)}_{\mathrm{PQG}+T_2'}(\lambda)=ME^{(1)}_{\mathrm{PQG}+T_2'}(\lambda)$ at
finite $\lambda$.

\section{Numerical results}\label{sec:numerics}

Corollary~\ref{cor:mp3} states that PQG$+T_2'$ is exact through third order.
We test this on linear H$_4$ with the full M{\o}ller--Plesset Hamiltonian,
whose third-order coefficient does not vanish. Many of the model Hamiltonians
that are useful at second order cannot test it: the doubles-only models are
even in $\lambda$, and the Hubbard chain at half filling has $E_3=0$ by
particle--hole symmetry. Second-order results for Hastings's model, the
open Hubbard chain at half filling, linear H$_4$ at four distances,
doubles-only models with random quasiparticle energies and couplings, and the
replication limit of many identical copies are given in
Sec.~\suppref{s:sec:secondorder}; for H$_4$, PQG
overestimates the second-order correlation energy by a factor of
\numHfourPqgMin--\numHfourPqgMax, and $T_2$ reproduces MP2 within the numerical
accuracy in all cases studied.

\subsection{Computational details}
The relaxations are solved as semidefinite programs with
Clarabel\cite{Clarabel2024} (version~\numClarabelVersion); the formulation and
the solver settings are given in Sec.~\suppref{s:sec:solver}. Molecular
integrals of linear H$_4$ with equal spacing $R=1.0$~\AA{} were computed with
PySCF\cite{PySCF2020} (version~\numPyscfVersion) in the STO-6G basis from the
canonical RHF reference. The M{\o}ller--Plesset coefficients were obtained
exactly by Rayleigh--Schr\"odinger perturbation theory in the space of
$N$-electron determinants, in which $F$ is diagonal: $E_2=\numMpThreeEtwo$
and $E_3=\numMpThreeEthree$~m$E_\mathrm{h}$. Exact energies were obtained by
diagonalization in the $N$-electron space.

We report the third-order ratio
\begin{equation}
  r_3(\lambda)=1+\frac{E(\lambda)-E_C(\lambda)}{\lambda^3|E_3|},
  \label{eq:r3}
\end{equation}
which tends to one as $\lambda\to0$ if and only if the bound is exact through
third order. Because $E_C\le E$, $r_3(\lambda)\ge1$ in exact arithmetic. The
primal--dual gaps are at most $\numMpThreeGapMax~E_\mathrm{h}$.

\subsection{Results}

\begin{table}
\caption{Third-order ratio $r_3(\lambda)$ of Eq.~\eqref{eq:r3} for linear
H$_4$ (STO-6G, $R=1.0$~\AA, full Hamiltonian); $r_3\to1$ means exactness
through MP3.}
\label{tab:mp3}

\begin{tabular}{ccccc}
\toprule
$\lambda$ & $\lambda^3|E_3|$ ($E_\mathrm{h}$) & PQG & PQG$+T_2$ & PQG$+T_2'$ \\
\midrule
0.1 & $1.6\times10^{-5}$ & 1.9815 & 0.9992 & 0.9955 \\
0.2 & $1.3\times10^{-4}$ & 1.5176 & 0.9997 & 0.9996 \\
0.3 & $4.3\times10^{-4}$ & 1.3634 & 1.0000 & 0.9999 \\
0.4 & $1.0\times10^{-3}$ & 1.2867 & 1.0000 & 1.0000 \\
\bottomrule
\end{tabular}
\end{table}

Table~\ref{tab:mp3} shows the ratios. For PQG, $r_3$ grows as $\lambda$
decreases, because PQG already misses the second-order coefficient, so that
$r_3-1$ is proportional to $1/\lambda$. For PQG$+T_2'$, $r_3$ equals unity
within the numerical accuracy for every $\lambda$ from \numMpThreeLamMin{} to
\numMpThreeLamMax: the third-order term $\lambda^3E_3$ is reproduced to within
$\numMpThreeDevMax~E_\mathrm{h}$, as Corollary~\ref{cor:mp3} predicts. Values
slightly below unity reflect solver error, because $r_3\ge1$ in exact
arithmetic. PQG$+T_2$ behaves in the same way for this molecule; no theorem
covers this case (Sec.~\ref{sec:t2}), and the system is too small to
distinguish $T_2$ from $T_2'$.

\section{The \texorpdfstring{$T_2$}{T2} condition}\label{sec:t2}

The $T_2$ condition has no linear terms. For linear H$_4$, it agrees with
$T_2'$ through third order (Sec.~\ref{sec:numerics}), but no theorem covers
it. We examine how much of the one-orbital sum rule it can still enforce without the single
quasiparticle operator $\psi_p$ on which Theorem~\ref{thm:t2p} relies. The
obstruction is visible in Eqs.~(35) and (36) of Mazziotti's
work:\cite{Mazziotti2006} contracting the $T_2$ basis yields
$-(a_q^\dagger+a_q)\Nop$, in which the creation and annihilation parts of the
linear term are tied together, whereas a three-index basis whose operators all
change the number of electrons in the same direction yields
$-a_q^\dagger\Nop$, which acts at fixed $N$ as the linear operator
$a_q^\dagger$ (Sec.~\suppref{s:sec:t2obstruction}). $T_2$ therefore contains no
operator that removes one quasiparticle and nothing else. It does contain
cubic operators that remove one quasiparticle while counting others, and these
give two families of weaker sum rules.

The first family replaces $\psi_p$ by $\psi_p^\dagger L$, an operator that
creates a quasiparticle in $p$ weighted by a combination $L$ of the
quasiparticle numbers of other orbitals. The resulting rule is the sum rule of
$p$, with each double excitation weighted by the value of $L$ on its other
three orbitals.

\begin{proposition}[dressed sum rule]\label{prop:dressed}
Let $L=\sum_r\omega_rq_r$ with real $\omega_r$, $\omega_p=0$, and $\sum_i\omega_i=0$.
Then $X=\psi_p^\dagger L$ or $X^\dagger$ is an element of $T_2$, and, on a
feasible curve with the expansion of Eq.~\eqref{eq:expansion}, the
second-order coefficient
$\nu_L=\lim_{\lambda\to0}\lambda^{-2}\ev{L^2}=\sum_r\omega_r^2\nu_r+2\sum_{r<s}\omega_r\omega_s\nu_{rs}$
satisfies
\begin{equation}
  \nu_L\ge\sum_{(ij,ab)\ni p}\big(L_{ij;p}^{ab}\big)^2\big(c_{ij}^{ab}\big)^2,
\end{equation}
where $L_{ij;p}^{ab}$ is the sum of $\omega_r$ over the three orbitals of
$ij\to ab$ other than $p$.
\end{proposition}
\begin{proof}[Proof sketch]
The condition $\sum_i\omega_i=0$ removes the constant that the holes
would produce, so that $X$ is cubic and annihilates $|\HF\rangle$ from both
sides; then $\{X,X^\dagger\}=L^2$, and Lemma~\ref{lem:schur} gives the claim
(Sec.~\suppref{s:sec:dressed}).
\end{proof}

The second family is the pair sum rule of Proposition~\ref{prop:pair} with a
third orbital $r$ as a spectator: it bounds the pair occupation of $p$ and $q$
corrected for the occupations of $r$ by the coherences of the double
excitations that contain $p$ and $q$ but not $r$.

\begin{proposition}[spectator sum rule]\label{prop:spectator}
For orbitals $p\ne q$ and $r\notin\{p,q\}$ such that
$X=\psi_p^\dagger\psi_q^\dagger\psi_r$ or $X^\dagger$ is an element of $T_2$,
\begin{equation}
  \nu_{pq}+\nu_r-\nu_{pr}-\nu_{qr}\ge\sum_{(ij,ab)\ni p,q;\,\not\ni r}\big(c_{ij}^{ab}\big)^2 ,
\end{equation}
where the sum runs over the double excitations that contain $p$ and $q$ but
not $r$.
\end{proposition}
\begin{proof}[Proof sketch]
The left-hand side is the second-order coefficient of
$\ev{\{X,X^\dagger\}}$, and Lemma~\ref{lem:schur} applies with the products of
the quasiparticle annihilators of $r$ and of the other two orbitals of each
excitation in the range (Sec.~\suppref{s:sec:spectator}). Whether $X$ or
$X^\dagger$ belongs to $T_2$ depends on the types of $p$, $q$, and $r$; only
those rows are used.
\end{proof}

For Hastings's model, these weaker rules suffice. A certificate that combines
one dressed term with the pair sum rules of Proposition~\ref{prop:pair}
restores the second-order coefficient of PQG$+T_2$
(Sec.~\suppref{s:sec:hastings}). In terms of the excitation energy $|\varepsilon_{ij}^{ab}|=4$ of each double excitation,
the pair terms account for three units and a single $T_2$ element, a creator in the shared orbital dressed with the quasiparticle
numbers of the other orbitals of the two excitations, for the fourth. No linear operator bounds
the occupation of the shared orbital directly, so the mechanism differs from
that of Theorem~\ref{thm:t2p}. The certificate establishes the
energy-weighted inequality for the orbital energies of the model, not the
one-orbital rule.

The one-orbital rule itself does not follow from $T_2$. A simple case in
which a partner is missing already shows this: two double excitations that
share a single orbital.

\begin{proposition}\label{prop:t2fail}
Consider eight spin orbitals, of which $i$, $j$, $k$, and $l$ are occupied and
$a$, $b$, $c$, and $d$ are virtual, and the two double excitations $ij\to ab$
and $ik\to cd$, which share only the orbital $i$. There is a curve of RDMs
through the Hartree--Fock point that satisfies the PQG$+T_2$ conditions at
fixed $N$ for all sufficiently small $\lambda\ne0$, has the expansions of
Eq.~\eqref{eq:expansion} with $(c_{ij}^{ab})^2=(c_{ik}^{cd})^2=1$, and has
$\nu_i=\numCexNuShared<w_i(c)=\numCexWShared$. Consequently, for
$E_i=\numCexEShared$, $E_p=1$ for $p\ne i$, $\ev{ab\|ij}=\varepsilon_{ij}^{ab}c_{ij}^{ab}$,
$\ev{cd\|ik}=\varepsilon_{ik}^{cd}c_{ik}^{cd}$, and $W=0$, the bound
$E_C(\lambda)$ of $C=\mathrm{PQG}+T_2$ satisfies
$\limsup_{\lambda\to0}\lambda^{-2}[E_C(\lambda)-E_{\HF}(\lambda)]\le\numCexObjective$,
whereas $E_2=\numCexEtwo$.
\end{proposition}
\begin{proof}[Proof sketch]
The curve is defined by a Hermitian operator $\rho(\lambda)$ of unit trace on
the $N$-electron space, with the Hartree--Fock projector at zeroth order,
coherences between $|\HF\rangle$ and the two doubly excited determinants at first
order, and diagonal weights on all determinants at second order. It is not
positive, but its RDMs satisfy the trace and contraction conditions exactly,
and each matrix of the $D_1$, $Q_1$, $P$, $Q$, $G$, and $T_2$ conditions has the
form $M_0+\lambda M_1+\lambda^2M_2$. In exact rational arithmetic, every block
satisfies the converse of Lemma~\ref{lem:schur}: with $K$ a basis of the kernel of
$M_0$, $K^\dagger M_1K=0$, and the Schur complement
$K^\dagger M_2K-K^\dagger M_1M_0^{+}M_1K$ is positive definite. Hence, every
block is positive definite for sufficiently small $\lambda\ne0$. Along the
curve, the energy is exactly $E_{\HF}(\lambda)$ plus $\lambda^2$ times the
bracket of Eq.~\eqref{eq:tangent}, which equals $\numCexObjective$ for the
stated Hamiltonian (Sec.~\suppref{s:sec:t2fail}).
\end{proof}

The curve violates the rule by placing large second-order occupations on the
other orbitals, which the cubic operators of $T_2$ accept, while the shared
orbital carries less than the total weight of its two double excitations; a
linear operator in the shared orbital, as in $T_2'$, excludes it. Because the
violating curve is costly in the other orbitals, the energy deficit appears only
when the shared orbital is high in energy. The same holds on the excitation set
of Hastings's model, in which the shared orbital is virtual: with $E_p=1$ for
all other orbitals and couplings with $t=\pm1$, the PQG$+T_2$ ratio is unity
within $\numCexScanTol$ for a shared-orbital energy up to \numCexScanOkMax{}
and exceeds unity from \numCexScanFailMin{} on, reaching \numCexScanRatioMax{}
at \numCexScanRatioMaxE{} (Sec.~\suppref{s:sec:t2fail}). This is consistent
with Theorem~\suppref{thm:hastings-t2}, which concerns the energies of
Hastings's model, and with the random energies between \numReEMin{} and \numReEMax{} of
Sec.~\suppref{s:sec:secondorder}.
Proposition~\ref{prop:t2fail} also shows that
Propositions~\ref{prop:dressed} and \ref{prop:spectator}, which follow from
$T_2$, cannot be combined into the one-orbital rule in general.

What remains open is the energy-weighted inequality for the orbital energies of a
given molecule, which suffices for that molecule by
Proposition~\ref{prop:criterion}. The counterexamples above
require one quasiparticle energy that is large compared with the others,
together with couplings for which the first-order amplitudes are of order one;
whether such a combination arises from molecular orbital energies and
integrals is not known. For linear H$_4$ and the Hubbard chain, the PQG$+T_2$
bound reproduces MP2 within the numerical accuracy (Sec.~\ref{sec:numerics}).

\section{Discussion}\label{sec:discussion}

The PQG ratios for H$_4$ (Sec.~\suppref{s:sec:secondorder}) are consistent with the overestimates of the
correlation energy reported for H$_2$O by Nakata, Ehara, and
Nakatsuji\cite{Nakata2002} and for several molecules by Juh\'asz and
Mazziotti:\cite{JuhaszMazziotti2004} a ratio $r_0>1$ of the second-order
coefficients implies a recovered fraction $r_0$ in the limit $\lambda\to0$.
At finite $\lambda$, the fraction also includes higher-order contributions,
which accounts for its variation with $\lambda$ in Ref.~\citenum{Nakata2002}.
The limit also gives a basis at weak coupling for the premise of the
correction of Ref.~\citenum{JuhaszMazziotti2004}, that the recovered fraction
depends only weakly on $\lambda$: as $\lambda\to0$, it tends to the constant
$r_0$, which is fixed by the double excitations and the quasiparticle energies.
The present analysis shows that this overestimate is a second-order effect and
that it is removed by $T_2'$ in general and, within the numerical accuracy, by
$T_2$ for linear H$_4$ and the Hubbard chain, but not by $T_2$ in general
(Proposition~\ref{prop:t2fail}).

Table~\ref{tab:status} lists the status of the results. Among the lower bounds,
Theorems~\ref{thm:partner} and \ref{thm:t2p} and Corollary~\ref{cor:mp3} are
proved by certificates. The failure of PQG is proved for Hastings's model
(Proposition~\suppref{prop:hastings}) and established numerically for H$_4$.

\begin{table}
\caption{Status of the results.}
\label{tab:status}
\begin{tabular}{p{0.52\columnwidth}p{0.40\columnwidth}}
\toprule
Statement & Status \\
\midrule
Lemma~\ref{lem:reduction}: $W$ changes the bound only at third order & Proved \\
Thm.~\ref{thm:partner}: partner condition $\Rightarrow$ PQG reproduces MP2 & Proved \\
Prop.~\suppref{prop:hastings}: exact PQG coefficient of Hastings's model & Proved; construction verified \\
Thm.~\ref{thm:t2p}: PQG$+T_2'$ reproduces MP2 & Proved; certificate of Ref.~\citenum{Hastings2022} \\
Cor.~\ref{cor:mp3}: PQG$+T_2'$ reproduces MP3 & Proved with the construction of Ref.~\citenum{Hastings2024} \\
Prop.~\ref{prop:ph}: independent borders do not strengthen $T_2'$ at fixed $N$ & Known;\cite{BraamsPercusZhao2007} explicit identity proved \\
Thm.~\suppref{thm:hastings-t2}: PQG$+T_2$ exact at second order for Hastings's model & Proved; identity verified exactly \\
PQG$+T_2'$ (and PQG$+T_2$) reproduce MP3 for linear H$_4$ & Numerical (Table~\ref{tab:mp3}) \\
Prop.~\ref{prop:equiv}: MP2 for all positive orbital energies and all couplings $\Leftrightarrow$ one-orbital sum rule & Proved (tangent problem) \\
PQG fails at second order for H$_4$ and the Hubbard chain & Numerical \\
PQG$+T_2$ reproduces MP2 for H$_4$ and the Hubbard chain & Numerical; no counterexample within the accuracy \\
Prop.~\ref{prop:extensive}: PQG$+T_2'$ (and PQG with partners) size extensive at second order, uniformly in $k$ & Proved; for $T_2'$, error $O(\lambda^4)$ per copy by Cor.~\ref{cor:uniform} \\
PQG coefficient worsens in the replication limit ($M\to\infty$ first), Hubbard chain & Numerical; relies on Ref.~\citenum{NakataReplication} \\
Same for the H$_4$ cluster & Indicative; relies on Ref.~\citenum{NakataReplication} \\
PQG$+T_2$ gives MP2 in the replication limit & Numerical (local lower bound, Sec.~\suppref{s:sec:replication}); relies on Ref.~\citenum{NakataReplication} \\
PQG$+T_2$ reproduces MP2 for random energies of order one on the Hastings and H$_4$ excitation sets & Numerical \\
Prop.~\ref{prop:t2fail}: PQG$+T_2$ does not imply the one-orbital sum rule; its second-order coefficient can fall below $E_2$ & Proved; certificate verified exactly \\
PQG$+T_2$ falls below MP2 on Hastings's excitation set for a high shared-orbital energy & Numerical \\
PQG$+T_2$ reproduces MP2 for molecular orbital energies and integrals & Open \\
\bottomrule
\end{tabular}
\end{table}

Nakata and Yasuda found that the PQG energy per molecule of noninteracting
copies decreases as the number of copies increases.\cite{NakataYasuda2009} The
second-order analysis locates part of this behavior. When the replication
limit is taken first, the PQG coefficient itself can change
(Sec.~\suppref{sec:replication}), whereas $T_2'$ keeps the energy per copy exact
through third order, uniformly in the number of copies
(Proposition~\ref{prop:extensive} and Corollary~\ref{cor:uniform}), and $T_2$
shows no second-order deviation within the numerical accuracy of the models
studied.

Hastings has also considered partitions in which strong density--density
interactions are included in the zeroth-order Hamiltonian.\cite{Hastings2026}
In the tangent formulation, such terms add pair occupations to the
second-order objective with coefficients of either sign
(Sec.~\suppref{s:sec:densitydensity}). For nonnegative coefficients, the
one-orbital and pair sum rules suffice; for negative ones, the pair rule bounds
the wrong side. Whether PQG$+T_2'$ reproduces the second-order coefficient for
such partitions is left open here.

Three questions remain open. The first, and in our opinion the most important,
whether the positive semidefiniteness of $T_2$ alone, without the linear
operators of $T_2'$, implies the energy-weighted inequality that guarantees MP2
for the orbital energies and integrals of molecules. The one-orbital sum rule,
and with it MP2 for all positive orbital energies, does not follow
(Proposition~\ref{prop:t2fail}), so any such result must use the orbital
energies; Hastings's model exhibits one such mechanism in the smallest case
(Theorem~\suppref{thm:hastings-t2}).
The next test is the H$_4$ cluster of four excitations, for which the dual of
the $T_2$ tangent problem should reveal the operators required beyond
Propositions~\ref{prop:dressed} and \ref{prop:spectator}. The second question
concerns a characterization of the systems for which PQG fails; an orbital
without a partner is necessary but not sufficient, and no closed-form criterion
is available. The third question concerns extended systems. The certificates
rely on $E_p>0$ in a finite basis, and the remainders they leave depend on the
gap. When the gap closes, the second-order energy itself need not be finite:
in the uniform electron gas with free-electron orbital energies, the
second-order direct term diverges logarithmically in the thermodynamic
limit,\cite{Macke1950,GellMannBrueckner1957} and with Hartree--Fock orbital
energies, perturbative methods remain divergent for metals, as shown
numerically.\cite{ShepherdGrueneis2013}
For such systems, the relevant question is not whether a relaxation reproduces
MP2 but how its bound behaves relative to the resummed correlation energy,
which requires estimates that are uniform in the system size.

\section{Conclusions}

The second-order coefficient of a 2-RDM lower bound in the
M{\o}ller--Plesset partition is governed by a one-orbital sum rule that the
exact state satisfies. The $P$, $Q$, and $G$ conditions enforce a pair version
of this rule, which suffices when every orbital has a partner but fails for
Hastings's model and, numerically, for linear H$_4$. The $T_2'$ condition of
Braams, Percus, and Zhao enforces the one-orbital rule directly and reproduces
MP2 for every closed-shell system with a gap; its certificate is Hastings's
fragment of the three-particle positivity conditions. The standard fixed-$N$
PQG$+T_2'$ relaxation is, moreover, exact through MP3 for a canonical RHF
reference with a gap in a finite basis: its second-order exactness follows from
the one-orbital sum rule, and its third-order exactness follows by embedding
Hastings's number-conserving construction into $T_2'$
(Corollary~\ref{cor:mp3}). For noninteracting copies at a fixed total number
of electrons, the resulting error of order $\lambda^4$ per copy is uniform
in the number of copies (Corollary~\ref{cor:uniform}). The $T_2$ condition
without linear terms reproduces the second-order coefficient for Hastings's
model, as shown by an explicit certificate (supplementary material), reproduces
the third-order coefficient of linear H$_4$ numerically, and reproduces MP2 for
the molecular and lattice models studied within the numerical resolution. It
does not, however, enforce the one-orbital sum rule: for two double
excitations that share one orbital, an explicit feasible curve violates the
rule, and the second-order coefficient of the PQG$+T_2$ bound falls below that
of MP2 when the shared orbital is high in energy.

\section*{Data Availability}
The data and scripts that support the findings of this study are openly
available in Zenodo at \url{https://doi.org/10.5281/zenodo.24705810}, in the
\texttt{data/} and \texttt{scripts/} directories of the archive.

\bibliography{references}
\end{document}